\pdfoutput=1
\documentclass[letterpaper,journal]{IEEEtran}
\usepackage{tikz}
\usetikzlibrary{positioning, arrows.meta, shapes.geometric, calc, automata}
\usepackage{amsmath,amsfonts}
\usepackage{mathrsfs}
\usepackage{amsthm}
\usepackage{algorithmic}
\usepackage{algorithm}
\usepackage{array}
\usepackage[font=footnotesize]{caption}
\usepackage{subcaption}
 \usepackage{textcomp}
\usepackage{stfloats}
\usepackage{url}
\usepackage{verbatim}
\usepackage{graphicx}
\graphicspath{{Figures/}{./}}
\usepackage{cite}
\usepackage{adjustbox}
\usepackage{lmodern}
\usepackage{romannum}
\usepackage{xcolor}
\definecolor{revcolor}{RGB}{178,24,43}

\newtheorem{lemma}{Lemma}
\theoremstyle{definition}

\theoremstyle{plain}
\newtheorem{theorem}{Theorem}
\newtheorem{remark}{Remark}

\usepackage{pgfplots}
\pgfplotsset{compat=1.18}
\usepgfplotslibrary{groupplots}
\usetikzlibrary{arrows.meta}
\definecolor{stableblue}{RGB}{45,120,205}
\definecolor{droopgreen}{RGB}{35,150,100}
\definecolor{noseorange}{RGB}{220,110,30}
\definecolor{shadegray}{RGB}{235,240,248}
\pgfmathsetmacro{\Vs}{1.0}
\pgfmathsetmacro{\X}{0.5}
\pgfmathsetmacro{\Pmin}{0.3}
\pgfmathsetmacro{\Pmax}{0.65}
\pgfmathsetmacro{\fzero}{50}
\pgfmathsetmacro{\Rd}{2.0}
\pgfmathsetmacro{\Prefo}{0.1}%
\pgfmathsetmacro{\Pnose}{\Vs*\Vs/(2*\X)}
\pgfmathsetmacro{\Vssq}{\Vs*\Vs}
\pgfmathsetmacro{\Vsfour}{\Vs*\Vs*\Vs*\Vs}
\pgfmathsetmacro{\Xsq}{\X*\X}
\pgfmathsetmacro{\Vnose}{\Vs/sqrt(2)}
\pgfmathsetmacro{\Vhi}{sqrt((\Vssq+sqrt(\Vsfour-4*\Xsq*\Pmin*\Pmin))/2)}
\pgfmathsetmacro{\Vlo}{sqrt((\Vssq+sqrt(\Vsfour-4*\Xsq*\Pmax*\Pmax))/2)}
\pgfmathsetmacro{\fhi}{\fzero-\Rd*(\Pmin-\Prefo)}
\pgfmathsetmacro{\flo}{\fzero-\Rd*(\Pmax-\Prefo)}
\pgfmathsetmacro{\VdeltaMid}{(\Vlo+\Vhi)/2}
\pgfmathsetmacro{\fdeltaMid}{(\flo+\fhi)/2}
\pgfmathsetmacro{\PaxisMax}{\Pnose*1.20}
\pgfmathsetmacro{\VaxisMin}{\Vnose-0.08}
\pgfmathsetmacro{\VaxisMax}{\Vhi+0.08}
\pgfmathsetmacro{\fyaxisMax}{\fzero+0.30}
\pgfmathsetmacro{\fyaxisMin}{\flo-0.30}

\begin{document}

\title{An Estimation-Based Disturbance Rejection Approach to Enhance the Performance of Modern Data Centers Supplying AI Workloads}

\author{Bijit Kumar Dey, Mohammed Tuhin Rana, and Murti Salapaka}

\markboth{ Prepared for Submission in IEEE Transactions on Smart Grid}%
{Dey \MakeLowercase{\textit{et al.}}: Grid--Modern Data Center Interaction Using Grid-Forming Inverters}

\maketitle

\begin{abstract}
 Modern data centers (MDCs) house the computational infrastructure associated with artificial intelligence (AI). The AI workloads go back and forth between high- and low-intensity computational phases.
Consequently, the power demanded by these MDCs varies rapidly. With the growing adoption of AI, this unique power signature of MDCs, and its effect on the power system, demand critical attention. In general, MDCs can operate in two distinct modes: grid-connected mode and islanded mode. In this paper, we analyze the issues regarding these modes of MDCs. In particular, when the MDC is grid-connected, these loads can induce undesired forced oscillations; when the MDC is islanded but intends to connect to the grid, these loads impose difficulty in meeting resynchronization requirements. The proposed grid-friendly, load-aware, and data-driven countermeasures to both of these issues include two data-driven load estimation methods, namely a polynomial-based estimator with dynamically varying coefficients and a neural-network-based estimator. Both of these techniques can be applied to the inverter-based resources (IBRs) in MDCs through the supervisory (or plant-level) control of MDCs, in a resource-agnostic manner. We conduct simulation studies using \textit{MATLAB/Simulink} and \textit{OPAL-RT/RT-LAB} that, on the one hand, expose the risk that the data center load poses to the power system of the MDC and to the grid, and, on the other hand, validate the efficacy of our proposed solutions in mitigating the risks.
\end{abstract}

\section{Introduction}
\IEEEPARstart{T}{he} widespread application and adoption of AI~\cite{doe_genesis_mission} brings the challenges associated with its power requirements~\cite{li_unseen_2024,LLTF2025Characteristics}. AI workloads are
serviced through a large fleet of graphics processing units (GPUs), and as the workloads go back and forth between computationally intensive and computationally light phases, the corresponding power consumption by the GPUs also goes through a rapid variation between high and low power levels~\cite{li2025ai}. If unmitigated, these rapid variations, by inducing forced oscillation (FO)~\cite{nerc2017forcedoscillations} into the adjacent power system, can negatively impact its stability and operation. Consequently, the MDCs appear as potential liabilities to the grid. The risk of destabilization is amplified by the fact that the frequencies of oscillation associated with the power demanded by the MDCs are shown to be in the range of inter-area modes of oscillation~\cite{nerc2017forcedoscillations,ko_wide-area_2025}. To counteract this effect, entities such as the Midcontinent Independent System Operator (MISO) are recommending guidelines, which include constraints such as fixing allowable rates of change of power seen by the grid, and are actively modifying regulatory requirements~\cite{MISO_LLWG_Apr2026}. Such developments call for load-aware control of MDCs.

MDCs can operate in grid-connected mode and in islanded mode~\cite{vaidhynathan_vulcan_2025}, and they comprise two subsystems: the data center power system (DCPS) and the supervisory control (SC), or power plant controller (PPC)~\cite{IEEE2800_2022}. The DCPS comprises generating resources, such as synchronous generators, grid-forming IBRs (GFM IBRs) and uninterruptible power supply (UPS) units~\cite{chen_data_2023}, together with the data center load (DCL), which consists of GPU servers~\cite{OCP_ORV3_PSU_2024} and cooling loads. The GPU power demand fluctuates with variation in the computational intensity of the AI workload phase (training, fine-tuning or inference). Although an exact link between the two is difficult to establish, empirical observations~\cite{ko_wide-area_2025,li_unseen_2024,li2025ai} show that DCLs, due to the presence of GPUs, vary
at $0.5$--$1.5~[\mathrm{Hz}]$, with ramps as high as $1.9~[\mathrm{pu/s}]$~\cite{LLTF2025Characteristics}. The DCPS resources, coordinated by the SC, can be used to minimize the adverse effect of the DCL on the grid.

In this paper, we first analyze the grid--MDC interaction, whereby the DCL appears as a disturbance that affects the grid through the fraction of the DCL the grid supplies. Furthermore, we analyze the challenges associated with resynchronization of the MDC due to the DCL. We use this analysis to develop data-driven estimators that can estimate the DCL based on prior measurements. The disturbance estimators are then implemented in the SC and actuated through the GFM IBR and the UPS to minimize the effect of the DCL on the grid and to facilitate the resynchronization of the MDC, respectively.

Works such as~\cite{xie_enhancing_2025} and~\cite{ren_grid_2025} study, respectively, the low-voltage ride-through capability of MDCs and their use for fast frequency response (FFR), but do not acknowledge the variable nature of the DCL and its effect on the grid. Although the effect of the DCL is considered in~\cite{ko_wide-area_2025,chen_voltage_2025,kundu_managing_2025}, it is done through simulation studies:~\cite{chen_voltage_2025} shows the effect of the DCL on the voltage profile of the distribution system to which MDCs are connected, and~\cite{ko_wide-area_2025,kundu_managing_2025} show that the rapidly varying DCL leads to wide-area instabilities. In~\cite{ko2025mitigationdatacenterdemandramping}, these challenges are mitigated by an additional resource, e.g., a supercapacitor, with a discrete Kalman filter that estimates the rate of change of load power. Recent works~\cite{abera_taming_2026,you_source_2026,chen_gmpc_2026} likewise add a battery--supercapacitor storage system. Such solutions require additional hardware, may not be cost-effective, and do not fully utilize the flexibility of the resources in MDCs.

Thus, the present studies of grid--MDC interactions either assess the effect of the DCL through simulation or mitigate it with additional storage, without an analytical link between the DCL, generation resources in MDCs, and the power drawn from the grid. Moreover, they do not consider that MDCs operate in both the islanded and the grid-connected modes~\cite{vaidhynathan_vulcan_2025}. When the MDCs move from islanded mode to grid-connected mode through resynchronization, the differences in frequency, phase, and voltage magnitude at the point of common coupling (PCC) are required to meet the conditions imposed by the grid operators (e.g., IEEE 1547-2018~\cite{IEEE1547-2018}); yet resynchronization techniques~\cite{chakraborty2022active,amin2019} treat the load as a constant impedance, an assumption that the variable DCL violates. To address these gaps, the contributions of the paper are twofold:
\begin{itemize}
  \item Analyzing the effect of the DCL on the grid-connected operation of MDCs, and on the resynchronization operation of MDCs.
  \item Disturbance rejection through estimation of the DCL to minimize the effect of load variation on the grid and to facilitate resynchronization, applicable to any resource that accepts an active-power reference.
   \end{itemize}
Furthermore, the proposed control solutions are validated through electromagnetic transient (EMT) simulations using the MATLAB/Simulink platform and through real-time simulation using OPAL-RT/RT-LAB.

The remainder of the paper is structured as follows: Section~\ref{sec:power system model} presents the power system architecture, modes of operation and dynamic model of the MDC; Section~\ref{sec:problem_setup} describes the problems of its grid-connected operation and resynchronization; Section~\ref{sec:control_framework} provides the control framework; Section~\ref{sec:results} presents simulation-based validation of the analysis and the control framework; and Section~\ref{sec:conclusion} concludes the paper. Throughout, uppercase symbols denote total (large-signal) quantities (subscript $0$: operating-point value), and lowercase symbols denote perturbations around the operating point.
\section{Power System and Data Center Load}\label{sec:power system model}
In this section, we first present the power system architecture of the MDC. Then, we discuss the unique power signature of the DCL. Finally, we model the dynamics of the grid and of the generation/storage resources associated with MDCs, such as GFM and UPS.

\subsection{System Architecture and Modes of Operation}\label{subsec:sys_arch}
\begin{figure}[!t]
    \centering
    \begin{tikzpicture}[
        box/.style={rectangle, draw, thick, minimum width=1.1cm, minimum height=0.55cm, align=center, inner sep=2pt},
        greenbox/.style={box, fill=green!20},
        bluebox/.style={box, fill=blue!20},
        purplebox/.style={box, fill=purple!20},
        loadbox/.style={box, fill=orange!20},
        controller/.style={box, fill=white},
        arrow/.style={-Stealth, thick},
        line/.style={thick},
        ctrl/.style={thick, draw=gray!55, >={Stealth[length=2.4mm,width=1.8mm]}},
        meas/.style={fill=gray!55}
        ]
        \node[purplebox]  (purple) at (0,0) {Grid};
        \node[loadbox]    (load)   at (7,0) {DCL};
        \coordinate (swl) at (1.65,0);
        \coordinate (swr) at (2.1,0);
        \draw[line] (purple.east) -- ($(swl)+(-0.05,0)$);
        \draw (swl) circle (1.5pt);  \draw (swr) circle (1.5pt);
        \draw[line] (swl) -- ++(0.38,0.3);
        \node[below=3pt] at ($(swl)!0.5!(swr)$) {$S_\mathrm{g}$};
        \draw[line] ($(swr)+(0.05,0)$) -- (2.4,0) arc(180:0:0.075) arc(180:0:0.075) arc(180:0:0.075) -- (load.west);
        \node[above=3pt] at (2.625,0) {$X_\mathrm{g}$};
        \node[controller, fill=gray!15] (ctrl)  at (1.25,-1.45) {SC};
        \node[bluebox]    (blue)  at (3.25,-1.45) {GFM};
        \node[greenbox]   (green) at (4.95,-1.45) {UPS};
        \draw[line] (blue.north) -- (3.25,-0.6) arc(-90:90:0.075) arc(-90:90:0.075) arc(-90:90:0.075) -- (blue.north|-0,0);
        \node[right=1pt] at (3.325,-0.375) {$X_\mathrm{f}$};
        \draw[line] (green.north) -- (green.north|-0,0);
        \fill (blue.north|-0,0) circle (1.5pt);  \fill (green.north|-0,0) circle (1.5pt);
        \node[above=1pt] at ($(blue.north|-0,0)!0.5!(green.north|-0,0)$) {PCC};
        \draw[arrow] (purple.east) -- ++(0.5,0) node[above] {$P_\mathrm{g}$};
        \draw[arrow] (blue.north) -- ++(0,0.4) node[left] {$P_\mathrm{m}$};
        \draw[arrow] (green.north) -- ++(0,0.4) node[right] {$P_\mathrm{u}$};
        \draw[arrow] ($(load.west)+(-0.6,0)$) -- (load.west) node[above left=0pt and 5pt] {$P_\mathrm{l}$};
        \draw[ctrl, <->] (ctrl.east) -- (blue.west);
        \draw[ctrl, <->] ($(ctrl.south)+(0.3,0)$) -- ++(0,-0.45) -| (green.south);
        \fill[meas] (5.95,0) circle (1.5pt);
        \draw[ctrl, ->] (5.95,0) -- (5.95,-2.45) -| ($(ctrl.south)+(-0.3,0)$);
        \fill[meas] (1.25,0) circle (1.5pt);
        \draw[ctrl, ->] (1.25,0) -- (ctrl.north);
    \end{tikzpicture}
     \caption{Overview of the MDC with GFM IBR, SC, UPS, and DCL with the grid: $P_\mathrm{g}, P_\mathrm{m}, P_\mathrm{u},P_\mathrm{l}$ denote the power delivered by the grid, the GFM and the UPS, and consumed by the DCL, respectively.}\label{fig:data center_main}
\end{figure}
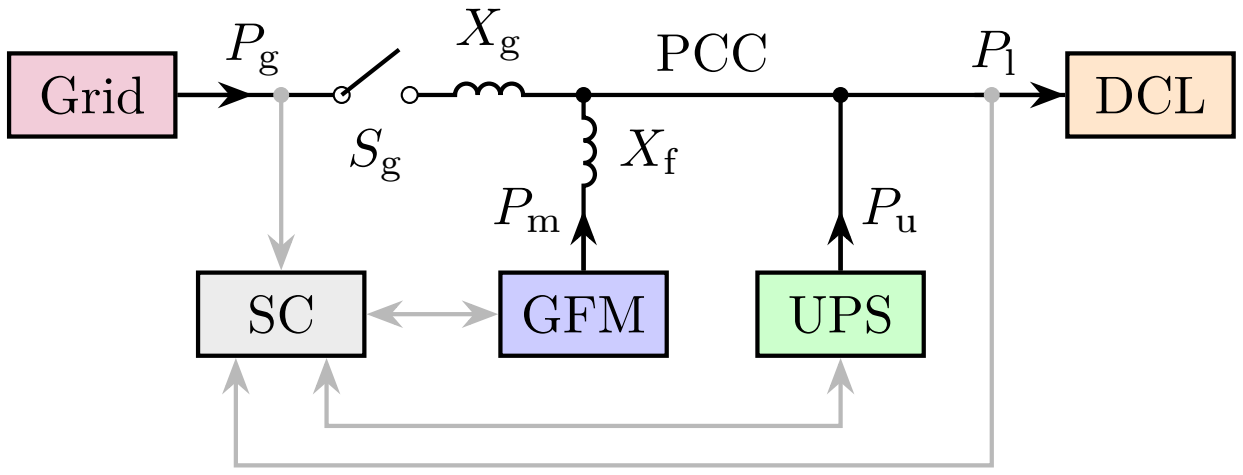

We analyze an MDC architecture whose DCPS comprises GFM IBR, UPS and DCL (which consists of server or IT load, and mechanical load)~\cite{jimenez-ruiz_data_2025} and is controlled by the SC. The MDC is connected to the grid through a switch, $S_\mathrm{g}$. This ensemble is depicted in Fig.~\ref{fig:data center_main}.

The power balance of the MDC, in both the grid-connected and islanded modes, is
\begin{equation}\label{eq:power_modes}
S_\mathrm{g}P_\mathrm{g}+P_\mathrm{m}=P_\mathrm{l},
\end{equation}
where $P_\mathrm{g}$, $P_\mathrm{m}$ and $P_\mathrm{l}$ denote the power delivered by the grid and the GFM, and consumed by the DCL, respectively (see Fig.~\ref{fig:data center_main}), in per unit~$[\mathrm{pu}]$. The grid-connected mode corresponds to $S_\mathrm{g}=1$ and the islanded mode to $S_\mathrm{g}=0$. Since resynchronization takes place while the MDC is islanded, $S_\mathrm{g}=0$ also during resynchronization.
\subsection{Data Center Load}\label{subsec:nature_load}
Based on our prior discussion, and empirical observation per~\cite{ko_wide-area_2025,li_unseen_2024,li2025ai}, we model the GPU fraction of the DCL as a variable power load that varies between the lower threshold of GPU power demand, $\underline{P}_\mathrm{gpu}$, and the upper threshold of GPU power demand, $\overline{P}_\mathrm{gpu}$, and, as a result, the DCL is given by
\begin{equation}\label{eq:power_gpu}
    P_\mathrm{l}=P_0+P_\mathrm{gpu},~P_\mathrm{gpu}\in [\underline{P}_\mathrm{gpu}, \overline{P}_\mathrm{gpu}],
\end{equation}
where $P_0$ is the power associated with cooling loads (which are assumed to remain constant and known), and $P_\mathrm{gpu}$ varies between its upper and lower thresholds with a frequency $f_\mathrm{gpu}$ such that $f_\mathrm{gpu}\in [0.5, 1.5]~[\mathrm{Hz}]$~\cite{ko_wide-area_2025}.\footnote{The DCL can be considered as a unity-power-factor load, since its power electronic components are usually equipped with power factor correction converters (PFCs)~\cite{chen_data_2023}; its nature could be deterministic~\cite{jimenez-ruiz_data_2025} or stochastic~\cite{ko_wide-area_2025,li_unseen_2024}.}
Such a variation in the power demanded by the DCL has a significant effect, not only on the MDC but also on its adjacent power system.

\subsection{System Dynamics}
We assume that the DCL, $P_\mathrm{l}$, varies around an operating point, $P_\mathrm{l,0}$, and we define the variation of the DCL as
\begin{equation}\label{eq:small_p_l}
    p_\mathrm{l}:=P_\mathrm{l}-P_\mathrm{l,0}.
\end{equation}
In~\eqref{eq:small_p_l}, $P_\mathrm{l,0}$ is the \emph{total} load at the operating point, i.e., $P_\mathrm{l,0}=P_0+P_\mathrm{gpu,0}$ per~\eqref{eq:power_gpu}; by~\eqref{eq:power_modes}, $P_\mathrm{l,0}=P_\mathrm{g,0}+P_\mathrm{m,0}$, where $P_\mathrm{g,0}$ and $P_\mathrm{m,0}$ denote the grid and GFM power output at that operating point, respectively, and $P_\mathrm{gpu,0}$ denotes the GPU power consumption at the operating point. Substituting~\eqref{eq:power_gpu} into~\eqref{eq:small_p_l} gives
\begin{equation}\label{eq:DCL_var}
    p_\mathrm{l}=P_\mathrm{gpu}-P_\mathrm{gpu,0}.
\end{equation}
 Considering that the voltage phasors pertaining to $P_\mathrm{l,0}$ are given by $V_\mathrm{g}\angle \delta_\mathrm{g,0}$ ($V_\mathrm{g}$ is the voltage magnitude in~$[\mathrm{pu}]$, and $\delta_\mathrm{g,0}$ is the phase angle in~$[\mathrm{rad}]$) for the grid and $V_\mathrm{m}\angle \delta_\mathrm{m,0}$ ($V_\mathrm{m}$ is the voltage magnitude in~$[\mathrm{pu}]$, and $\delta_\mathrm{m,0}$ is the phase angle in~$[\mathrm{rad}]$) at the PCC, regulated by the GFM, and that the system operates at the steady-state frequency, $\Omega_\mathrm{s}$ (taken here to be $2\pi60~[\mathrm{rad/s}]$), we can write the frequency dynamics of the grid, during the grid-connected mode, as
\begin{align}
    M_\mathrm{g}\dot{\omega}_\mathrm{g} + D_\mathrm{g}\omega_\mathrm{g} &= -p_\mathrm{g},\label{eq:swing}
\end{align}
where $M_\mathrm{g}~[{\mathrm{s^2/rad}}]$ is the inertia of the grid, $D_\mathrm{g}~[(\mathrm{rad}/\mathrm{s})^{-1}]$ is the damping of the grid, $\omega_\mathrm{g}~[\mathrm{rad/s}]$ is the deviation of the frequency from $\Omega_\mathrm{s}$, $\dot{}$ denotes the time-derivative operation, and $p_\mathrm{g}:=P_\mathrm{g}-P_\mathrm{g,0}$ is the perturbation around the operating point, $P_\mathrm{g,0}=\frac{V_\mathrm{g}V_\mathrm{m}}{X_\mathrm{g}}\sin(\delta_\mathrm{g,0}-\delta_\mathrm{m,0})$, assuming constant $V_\mathrm{g}, V_\mathrm{m}$ in the grid-tied mode and an inductive grid. In~\eqref{eq:swing}, $p_\mathrm{g}$ is
\begin{equation}\label{eq:power_transfer}
p_\mathrm{g}=K_\mathrm{s}\delta_{\mathrm{gm}},
    \end{equation}
where $K_\mathrm{s}=\frac{V_\mathrm{g}V_\mathrm{m}}{X_\mathrm{g}}\cos(\delta_\mathrm{g,0}-\delta_\mathrm{m,0})$ is the synchronizing power coefficient~\cite{Kundur1994}, with $X_\mathrm{g}$ the line reactance (in~$[\mathrm{pu}]$), and $\delta_{\mathrm{gm}}$ is given by
\begin{equation}\label{eq:angle_diff}
   \delta_{\mathrm{gm}}= \int^t_0 (\omega_\mathrm{g}(\tau)-\omega_\mathrm{m}(\tau))\mathrm{d}\tau,
\end{equation}
where $\omega_\mathrm{m}(t)$ is the deviation of the PCC frequency from $\Omega_\mathrm{s}$. The PCC frequency is governed by the droop law of the GFM and its dynamics:
\begin{align}
   \omega_\mathrm{m}&= -n_\mathrm{m}(P^\mathrm{f}_\mathrm{m}-P^\mathrm{ref}_\mathrm{m}),\label{eq:droop}\\
    \tau_\mathrm{m}\dot{P}^\mathrm{f}_\mathrm{m}+ P^\mathrm{f}_\mathrm{m}&= P_\mathrm{m}\label{eq:power_dyn},
\end{align}
where $n_\mathrm{m}$ is the active power-frequency droop coefficient, $\tau_\mathrm{m}$ is the filter time-constant associated with the active power droop of the GFM IBR, $P^\mathrm{f}_\mathrm{m}$ is the output of the low-pass filter, and $P^\mathrm{ref}_\mathrm{m}=P^\mathrm{ref}_\mathrm{m,0}+p^\mathrm{ref}_\mathrm{m}$ is the power reference, coming from the SC (shown in Fig.~\ref{fig:data center_main}): $P^\mathrm{ref}_\mathrm{m,0}$ is a constant setpoint, set by dispatch, and $p^\mathrm{ref}_\mathrm{m}$ is its time-varying part. At the operating point $\omega_\mathrm{m}=0$, so~\eqref{eq:droop}--\eqref{eq:power_dyn} give $P_\mathrm{m,0}=P^\mathrm{ref}_\mathrm{m,0}$ and, by~\eqref{eq:power_modes}, $P_\mathrm{g,0}=P_\mathrm{l,0}-P^\mathrm{ref}_\mathrm{m,0}$.

Along with these, we also introduce the dynamics of the UPS, where $P^\mathrm{ref}_\mathrm{u}$ is the UPS power-reference that is converted into a current-reference signal which is tracked by the current control loop of the UPS, with time-constant $\tau_\mathrm{u}$, and which outputs $P_\mathrm{u}$. The dynamics associated with the UPS are given as follows~\cite{yazdani_vsc_UPS}:
\begin{equation}
    \tau_\mathrm{u}\dot{P}_\mathrm{u} + P_\mathrm{u} = P^\mathrm{ref}_\mathrm{u} \label{eq:power_ups}.
\end{equation}
In what follows, we analyze the effect of the DCL on the MDC when it is connected to the grid and when it resynchronizes from the islanded mode.
\section{Effect of Data Center Load}\label{sec:problem_setup}
In this section, we relate the nature of the DCL to two problems: one associated with the grid-connected operation of the MDC and the other with its resynchronization.
\subsection{Effect of Data Center Load on the Grid }\label{subsec: on_grid_problem}
In what follows, we find it useful to rewrite the dynamics introduced thus far with a pertinent change of variables.
We begin by denoting the deviation of the output power of the GFM from $P_\mathrm{m,0}$ as $p_\mathrm{m}:=P_\mathrm{m}-P_\mathrm{m,0}$, and the deviation of the filtered output power of the GFM from $P_\mathrm{m,0}$ as $\rho_\mathrm{m}:=P^\mathrm{f}_\mathrm{m}-P_\mathrm{m,0}$; then,~\eqref{eq:droop}--\eqref{eq:power_dyn} become, in terms of $p_\mathrm{m},\rho_\mathrm{m}$,
\begin{equation}\label{eq:droop_dev}
\omega_\mathrm{m}=-n_\mathrm{m}\bigl(\rho_\mathrm{m}-p^\mathrm{ref}_\mathrm{m}\bigr),\qquad \tau_\mathrm{m}\dot\rho_\mathrm{m}+\rho_\mathrm{m}=p_\mathrm{m}.
\end{equation}
Furthermore, considering the power balance during the grid-connected mode, given by~\eqref{eq:power_modes}, we substitute $p_\mathrm{m}=p_\mathrm{l}-p_\mathrm{g}$ into~\eqref{eq:droop_dev}. The load then enters the dynamics~\eqref{eq:swing}--\eqref{eq:angle_diff},~\eqref{eq:droop_dev} only through the power filter of~\eqref{eq:power_dyn}. Let $p^\mathrm{f}_\mathrm{l}$ denote $p_\mathrm{l}$ passed through this filter, i.e., $\tau_\mathrm{m}\dot p^\mathrm{f}_\mathrm{l}+p^\mathrm{f}_\mathrm{l}=p_\mathrm{l}$ with $p^\mathrm{f}_\mathrm{l}(t_0)=p_\mathrm{l}(t_0)$, and let $\rho_\mathrm{m}':=\rho_\mathrm{m}-p^\mathrm{f}_\mathrm{l}$. With the states $\omega_\mathrm{g}$, $\delta_{\mathrm{gm}}$ and $\rho_\mathrm{m}'$, the MDC and its tie obey, exactly (see Appendix~\ref{app:ss} for the derivation),
\begin{equation}\label{eq:imprint_mdc}
\begin{bmatrix}\dot\omega_\mathrm{g}\\ \dot\delta_{\mathrm{gm}}\\ \dot\rho_\mathrm{m}'\end{bmatrix}=A\begin{bmatrix}\omega_\mathrm{g}\\ \delta_{\mathrm{gm}}\\ \rho_\mathrm{m}'\end{bmatrix}+b\,\bigl(p^\mathrm{f}_\mathrm{l}-p^\mathrm{ref}_\mathrm{m}\bigr),
\end{equation}
with
\begin{equation}\label{eq:A_sys}
A=\begin{bmatrix}
        -\frac{D_\mathrm{g}}{M_\mathrm{g}} &  -\frac{K_\mathrm{s}}{M_\mathrm{g}}&0 \\
       1  & 0& n_\mathrm{m}\\
        0  & -\frac{K_\mathrm{s}}{\tau_\mathrm{m}}& -\frac{1}{\tau_\mathrm{m}}
    \end{bmatrix},\qquad b=\begin{bmatrix}0\\ n_\mathrm{m}\\ 0\end{bmatrix}.
\end{equation}
Through the change of variables, $p_\mathrm{l}$ in~\eqref{eq:DCL_var}, which affected the grid through the GFM dynamics per~\eqref{eq:swing}--\eqref{eq:angle_diff},~\eqref{eq:droop_dev}, as $p_\mathrm{m}=p_\mathrm{l}-p_\mathrm{g}$ (in~\eqref{eq:droop_dev}), appears to directly affect the grid dynamics, i.e., $\delta_{\mathrm{gm}},\omega_\mathrm{g}$ through $p^\mathrm{f}_\mathrm{l}$, in~\eqref{eq:imprint_mdc}.

As a significant fraction of the GPU power is supplied by the grid, the variation of GPU power (in the range of $f_\mathrm{gpu}$ per~\eqref{eq:power_gpu}) appears as FO in the grid: $p_\mathrm{l}$ affects $p^\mathrm{f}_\mathrm{l}$, which affects $\delta_{\mathrm{gm}}$ per~\eqref{eq:imprint_mdc} and, in turn, $p_\mathrm{g}$ per~\eqref{eq:power_transfer}.

\subsection{Effect of Data Center Load on Resynchronization}\label{subsec:resynch_problem}
Considering the nature of the DCL, as described by~\eqref{eq:power_gpu}, we explore how its variation affects the PCC voltage and frequency.
In the islanded mode of operation, the power flow happens between two nodes. One node is voltage-stiff, as the GFM IBR maintains its voltage. The other node (i.e., the PCC, see Fig.~\ref{fig:data center_main}) is power-stiff, as the DCL demanding $P_\mathrm{l}$ power is connected at this node. Using quasi-steady-state analysis~\cite{Kundur1994} (since $f_\mathrm{gpu}\ll60~[\mathrm{Hz}]$ per~\eqref{eq:power_gpu}), we can write
\begin{equation}\label{eq:KVL_islanded}
    E_\mathrm{I}\angle\delta_\mathrm{I}= V_\mathrm{m}\angle0+Z_\mathrm{f}P_\mathrm{l}/V_\mathrm{m},~Z_\mathrm{f}=R_\mathrm{f}+jX_\mathrm{f},
\end{equation}
where $E_\mathrm{I}\angle\delta_\mathrm{I}$ is the voltage phasor maintained by the GFM IBR, $R_\mathrm{f}$ and $X_\mathrm{f}$ are the resistance and reactance (in $[\mathrm{pu}]$) of the feeder connecting the GFM IBR and the PCC, respectively (with $\frac{R_\mathrm{f}}{X_\mathrm{f}}\ll1$); $V_\mathrm{m}\angle0$ is the PCC voltage phasor, and $P_\mathrm{l}/V_\mathrm{m}$ is the unity-power-factor current drawn by the DCL.
The PCC voltage magnitude, $V_\mathrm{m}$, is
\begin{equation}\label{eq:load_voltage}
    V_\mathrm{m}\!=\!\left(\frac{(E_\mathrm{I}^2-2R_\mathrm{f}P_\mathrm{l})+\sqrt{(E_\mathrm{I}^2-2R_\mathrm{f}P_\mathrm{l})^2-4\vert Z_\mathrm{f}\vert^2P_\mathrm{l}^2}}{2}\right)^{1/2},
\end{equation}
where $\vert Z_\mathrm{f}\vert=\sqrt{R_\mathrm{f}^2+X_\mathrm{f}^2}$ (see Appendix~\ref{subsec: voltage_mag} for details). Note that~\eqref{eq:load_voltage} describes the nose curve (with the nose point, i.e., the maximum loadability, occurring when the discriminant in~\eqref{eq:load_voltage} is set to zero), widely studied in power systems~\cite{Kundur1994} to analyze the power transfer limit of a line from a voltage stability perspective. However, in the case of an MDC, the variable nature of the DCL leads to a fluctuation in the PCC voltage magnitude governed by~\eqref{eq:load_voltage}. Such variation has been recorded in the simulation studies conducted by~\cite{jimenez-ruiz_data_2025, chen_voltage_2025}.

\begin{figure}[!t]
\centering
\begin{tikzpicture}[font=\scriptsize]

\begin{groupplot}[
  group style={group size=1 by 2, vertical sep=0pt},
  scale only axis, width=6.75cm,
  xmin=-0.04, xmax=\PaxisMax,
  enlarge x limits=false,
  xtick=\empty, ytick=\empty,
  xticklabels={}, yticklabels={},
  minor tick num=0,
  every axis x line/.append style={-{Stealth[scale=0.8]}},
  every axis y line/.append style={-{Stealth[scale=0.8]}},
]

\nextgroupplot[
  height=2.2cm,
  ylabel={$V_\mathrm{m}$},
  ylabel style={font=\scriptsize, rotate=-90, at={(axis description cs:0, 1)}, anchor=south, yshift=-2pt},
  ymin=\VaxisMin, ymax=\VaxisMax,
  axis x line=bottom,
  axis y line=left,
  grid=none,
  clip=false,
]

\addplot[draw=none, fill=shadegray, fill opacity=0.80,
         domain=\Pmin:\Pmax, samples=120]
  {sqrt((\Vssq+sqrt(max(0,\Vsfour-4*\Xsq*x*x)))/2)} \closedcycle;

\addplot[stableblue, thick, domain=0:\Pnose, samples=250]
  {sqrt((\Vssq+sqrt(max(0,\Vsfour-4*\Xsq*x*x)))/2)}
  node[pos=0.0, above right, stableblue, font=\scriptsize, yshift=1pt, xshift=4pt]
    {$V_\mathrm{m}=\frac{1}{\sqrt{2}}\!\left((E_\mathrm{I}^2-2R_\mathrm{f}P_\mathrm
    l)+\sqrt{(E_\mathrm{I}^2-2R_\mathrm{f}P_\mathrm{l})^2-4|Z_\mathrm{f}|^2P_\mathrm{l}^2}\right)^{\!1/2}$};

\addplot[only marks, mark=*, mark size=2.2pt,
         mark options={fill=noseorange, draw=noseorange!60!black}]
  coordinates {(\Pnose, \Vnose)};

\addplot[only marks, mark=square*, mark size=2.2pt,
         mark options={fill=stableblue, draw=stableblue!60!black}]
  coordinates {(\Pmin, \Vhi)};
\addplot[only marks, mark=square*, mark size=2.2pt,
         mark options={fill=stableblue!60!white, draw=stableblue!60!black}]
  coordinates {(\Pmax, \Vlo)};

\addplot[black!38, dashed, thin]
  coordinates {(\Pmin,\VaxisMin)(\Pmin,\Vhi)};
\addplot[black!38, dashed, thin]
  coordinates {(\Pmax,\VaxisMin)(\Pmax,\Vlo)};
\addplot[noseorange!60!black, densely dotted, thin]
  coordinates {(\Pnose,\VaxisMin)(\Pnose,\Vnose)};

\addplot[black!32, densely dotted, thin]
  coordinates {(0,\Vhi)(\Pmin,\Vhi)};
\addplot[black!32, densely dotted, thin]
  coordinates {(0,\Vlo)(\Pmax,\Vlo)};
\addplot[noseorange!60!black, densely dotted, thin]
  coordinates {(0,\Vnose)(\Pnose,\Vnose)};

\node[left=2pt, font=\scriptsize] at (axis cs:0, \Vhi) {};
\node[left=2pt, font=\scriptsize] at (axis cs:0, \Vlo) {};
\node[font=\scriptsize, noseorange!80!black, anchor=south, inner sep=0pt]
  at (axis cs:{(\Pmin+\Pmax)/2}, \Vnose)
  {$E_\mathrm{I}\sqrt{\frac{|Z_\mathrm{f}|}{2|Z_\mathrm{f}|+2R_\mathrm{f}}}$};
\node[below=1pt, font=\scriptsize, noseorange!80!black]
  at (axis cs:\Pnose, \VaxisMin)
  {$\frac{E^2_\mathrm{I}}{2|Z_\mathrm{f}|+2R_\mathrm{f}}$};

\addplot[black!32, densely dotted, thin]
  coordinates {(\Pmin,\Vhi)(1.0,\Vhi)};
\addplot[black!32, densely dotted, thin]
  coordinates {(\Pmax,\Vlo)(1.0,\Vlo)};
\draw[-{Stealth[length=4pt]}, thick, noseorange!80!black]
  (axis cs:0.93,{\Vhi+0.05}) -- (axis cs:0.93,\Vhi);
\draw[-{Stealth[length=4pt]}, thick, noseorange!80!black]
  (axis cs:0.93,{\Vlo-0.05}) -- (axis cs:0.93,\Vlo);
\node[right, noseorange!80!black, font=\scriptsize]
  at (axis cs:0.94,\VdeltaMid) {$\delta V_\mathrm{m}=\overline{V}_\mathrm{m}-\underline{V}_\mathrm{m}$};

\nextgroupplot[
  height=1.7cm,
  ylabel={$\omega_\mathrm{m}$},
  ylabel style={font=\scriptsize, rotate=-90, at={(axis description cs:0, 0)}, anchor=north, yshift=2pt},
  xlabel={$P_\mathrm{l}$},
  xlabel style={font=\scriptsize,
                at={(axis description cs:1,1)},
                anchor=west, xshift=1pt},
  ymin=\fyaxisMin, ymax=\fyaxisMax,
  y dir=reverse,
  axis x line*=top,
  axis y line=left,
  grid=none,
  clip=false,
]

\fill[droopgreen!22, opacity=0.85]
  (axis cs:\Pmin,\fyaxisMax) -- (axis cs:\Pmin,\fhi)
  -- (axis cs:\Pmax,\flo)    -- (axis cs:\Pmax,\fyaxisMax) -- cycle;

\addplot[black!32, densely dash dot, thin, domain=0:\PaxisMax, samples=2]
  {\fzero};
\node[right, black!55, font=\scriptsize, yshift=-6pt]
  at (axis cs:\PaxisMax*0.95,\fzero) {$0$};

\addplot[droopgreen, thick, domain=0:\Pmax*1.15, samples=20]
  {\fzero-\Rd*(x-\Prefo)};
\node[anchor=west, droopgreen!70!black, font=\scriptsize, inner sep=1pt]
  at (axis cs:{\Pmax+0.03},{\fzero-0.45}) {$\omega_\mathrm{m}=-n_\mathrm{m}(P_\mathrm{l}-P^\mathrm{ref}_\mathrm{m,0})$};
\addplot[black!38, dashed, thin]
  coordinates {(\Prefo,\fyaxisMax)(\Prefo,\fzero)};
\addplot[only marks, mark=*, mark size=1.6pt,
         mark options={fill=droopgreen, draw=droopgreen!60!black}]
  coordinates {(\Prefo,\fzero)};

\addplot[only marks, mark=square*, mark size=2.2pt,
         mark options={fill=stableblue, draw=stableblue!60!black}]
  coordinates {(\Pmin,\fhi)};
\addplot[only marks, mark=square*, mark size=2.2pt,
         mark options={fill=stableblue!60!white, draw=stableblue!60!black}]
  coordinates {(\Pmax,\flo)};

\addplot[black!38, dashed, thin]
  coordinates {(\Pmin,\fyaxisMin)(\Pmin,\fhi)};
\addplot[black!38, dashed, thin]
  coordinates {(\Pmax,\fyaxisMin)(\Pmax,\flo)};

\addplot[black!32, densely dotted, thin]
  coordinates {(0,\fhi)(\Pmin,\fhi)};
\addplot[black!32, densely dotted, thin]
  coordinates {(0,\flo)(\Pmax,\flo)};

\node[left=2pt, font=\scriptsize] at (axis cs:0,\fhi) {};
\node[left=2pt, font=\scriptsize] at (axis cs:0,\flo) {};

\draw[->, >=stealth, thick, droopgreen!75!black]
  (axis cs:0.05,\fhi) -- (axis cs:0.05,\flo);
\draw[->, >=stealth, thick, droopgreen!75!black]
  (axis cs:0.05,\flo) -- (axis cs:0.05,\fhi);
\node[anchor=north west, droopgreen!75!black, font=\scriptsize, fill=white, inner sep=1pt]
  at (axis cs:0.06,{\flo+0.05}) {$\delta\omega_\mathrm{m}=\overline{\omega}_\mathrm{m}-\underline{\omega}_\mathrm{m}$};

\node[below=1pt, font=\scriptsize]
  at (axis cs:\Prefo, \fyaxisMax) {$P^\mathrm{ref}_\mathrm{m,0}$};
\node[below=1pt, font=\scriptsize]
  at (axis cs:\Pmin, \fyaxisMax) {$P_0+\underline{P}_\mathrm{gpu}$};
\node[below=1pt, font=\scriptsize]
  at (axis cs:\Pmax, \fyaxisMax) {$P_0+\overline{P}_\mathrm{gpu}$};

\end{groupplot}
\end{tikzpicture}
\caption{Effect of the DCL on the PCC frequency and voltage magnitude during resynchronization with $\delta V_\mathrm{m},\delta\omega_\mathrm{m}$ per~\eqref{eq:resynch_delta}.}
\label{fig:droop_curves}
\end{figure}
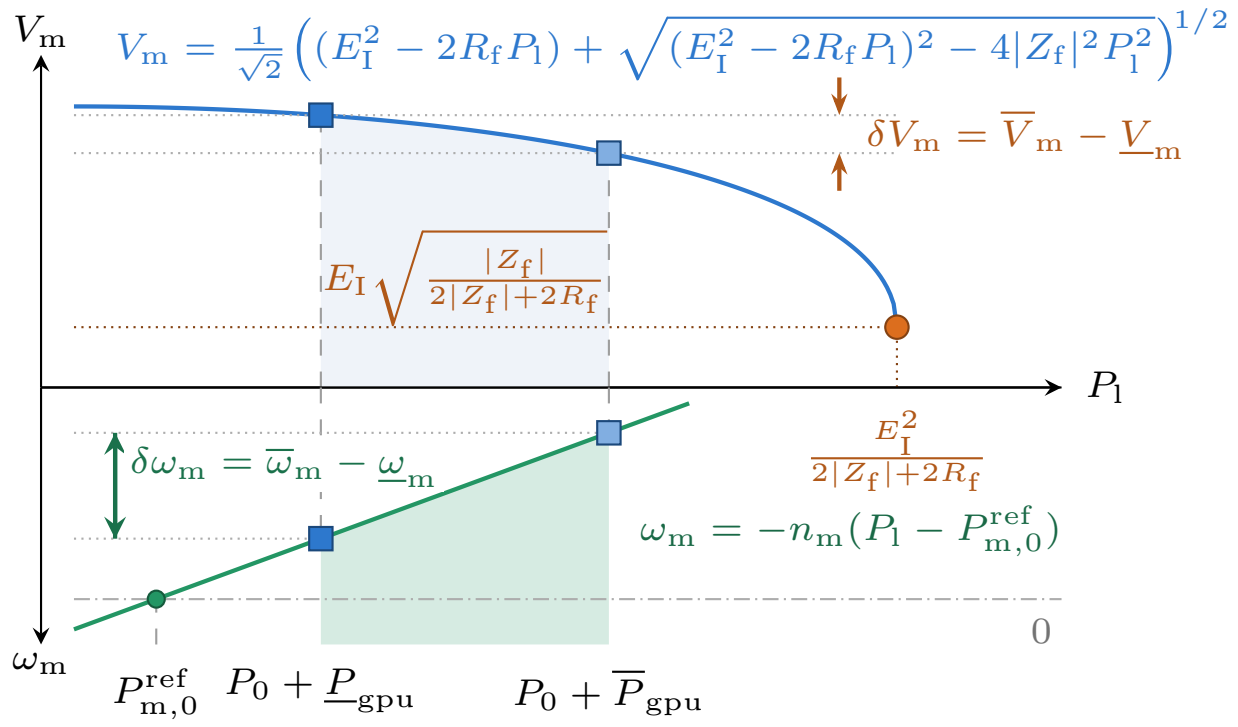

Overall, the DCL causes a variation in $V_\mathrm{m}$ (as per~\eqref{eq:load_voltage}) and a variation in {$\omega_\mathrm{m}(t)$} (as per~\eqref{eq:droop}, with $P^\mathrm{ref}_\mathrm{m}=P^\mathrm{ref}_\mathrm{m,0}$), and they are given by
\begin{equation}\label{eq:resynch_delta}
\delta V_\mathrm{m}=\overline{V}_\mathrm{m}- \underline{V}_\mathrm{m},\quad \delta\omega_\mathrm{m}=\overline{\omega}_\mathrm{m}-\underline{\omega}_\mathrm{m},
\end{equation}
where $\underline{V}_\mathrm{m}$ and $\overline{V}_\mathrm{m}$ are obtained by setting ${P}_\mathrm{l}=P_0+\overline{P}_\mathrm{gpu}$ and $P_\mathrm{l}=P_0+\underline{P}_\mathrm{gpu}$ (respectively) in~\eqref{eq:load_voltage}; $\underline{\omega}_\mathrm{m}=-n_\mathrm{m}(P_0+\overline{P}_\mathrm{gpu}-P^\mathrm{ref}_\mathrm{m,0})$ and $\overline{\omega}_\mathrm{m}=-n_\mathrm{m}(P_0+\underline{P}_\mathrm{gpu}-P^\mathrm{ref}_\mathrm{m,0})$ per~\eqref{eq:droop}. This is because the MDC is in the islanded mode, where $P_\mathrm{m}=P_\mathrm{l}$, and $P_\mathrm{l}$ varies slowly with $f_\mathrm{gpu}$, i.e., $\tfrac{1}{\tau_\mathrm{m}}\gg f_\mathrm{gpu}$ in~\eqref{eq:power_dyn}, such that $P^\mathrm{f}_\mathrm{m}\approx P_\mathrm{l}$. These variations are depicted in Fig.~\ref{fig:droop_curves}. The variation in~\eqref{eq:resynch_delta} (Fig.~\ref{fig:droop_curves}) is allowed in islanded mode, but to reconnect, the MDC must meet the resynchronization conditions of the grid operator (e.g.,~\cite[Table~5]{IEEE1547-2018}), which impose the following constraints:
\begin{equation}\label{eq:resynch_cond}
\tfrac{\delta V_\mathrm{m}}{2}\!\le\!\underset{T_\mathrm{synch}}{\max}|\Delta V|\!\le\!\overline{\Delta V},\,\tfrac{\delta\omega_\mathrm{m}}{4\pi}\!\le\!\underset{T_\mathrm{synch}}{\max}|\Delta f|\!\le\!\overline{\Delta f},
\end{equation}
where $\Delta V=V_\mathrm{g}-V_\mathrm{m}$ and $\Delta f=(\omega_\mathrm{g}-\omega_\mathrm{m})/(2\pi)$ are the grid--PCC mismatches in voltage magnitude and frequency, $\overline{\Delta V}$ and $\overline{\Delta f}$ denote their respective limits, and $\max$ is over the resynchronization window, $T_\mathrm{synch}$. Thus, $P_\mathrm{gpu}$ can affect $\delta V_\mathrm{m}$ and $\delta\omega_\mathrm{m}$ and lead to the violation of~\eqref{eq:resynch_cond} if $\delta V_\mathrm{m}>2\overline{\Delta V}$ or $\delta\omega_\mathrm{m}>4\pi\overline{\Delta f}$.

According to prior discussion, $P_\mathrm{gpu}$ has two effects: it reaches the grid in the grid-connected mode, per~\eqref{eq:DCL_var},~\eqref{eq:imprint_mdc}, and can violate~\eqref{eq:resynch_cond} during resynchronization. Next, we present a control framework that addresses both issues.

\section{Control Framework}\label{sec:control_framework}
In this section, we first show how disturbance estimation solves the two issues caused by the DCL: first, minimizing the effect of the DCL on the grid, and second, resynchronization. Then, we show two ways of designing the disturbance estimator and conclude with their implementation.

\subsection{Disturbance Rejection in Grid-connected Mode}\label{subsec: on_grid_sol}
 In what follows, we devise a disturbance rejection technique that minimizes the effect of the load on the grid variables, $\omega_\mathrm{g},\delta_{\mathrm{gm}}$ per~\eqref{eq:imprint_mdc}, as discussed in Section~\ref{subsec: on_grid_problem}.
\begin{theorem}[Estimation-based disturbance rejection]\label{thm:dist_rej}
Consider~\eqref{eq:imprint_mdc} with $M_\mathrm{g},D_\mathrm{g},K_\mathrm{s},n_\mathrm{m},\tau_\mathrm{m}>0$ and a continuously differentiable load variation $p_\mathrm{l}$. Let $\hat p_\mathrm{l}$ be an estimate of $p_\mathrm{l}$ with estimation error $e_\mathrm{p}:=p_\mathrm{l}-\hat p_\mathrm{l}$, and let the SC set the time-varying part of the GFM power reference to
\begin{equation}\label{eq:control_GFM}
p^\mathrm{ref}_\mathrm{m}=\hat{p}_\mathrm{l}.
\end{equation}
With $p^\mathrm{f}_\mathrm{l}$ and $\rho_\mathrm{m}'$ as in~\eqref{eq:imprint_mdc}, let $r:=p_\mathrm{l}-p^\mathrm{f}_\mathrm{l}$ be the part of the load variation that the power filter has not yet followed. Then, for every $\tau_\mathrm{m}>0$, the following hold:
    \begin{enumerate}
        \item [(\romannum{1})] the closed loop is, exactly,
        \begin{equation}\label{eq:closed_exact}
        \begin{bmatrix}\dot\omega_\mathrm{g}\\ \dot\delta_{\mathrm{gm}}\\ \dot\rho_\mathrm{m}'\end{bmatrix}=A\begin{bmatrix}\omega_\mathrm{g}\\ \delta_{\mathrm{gm}}\\ \rho_\mathrm{m}'\end{bmatrix}+[0~n_\mathrm{m}~0]^\top\bigl(e_\mathrm{p}-r\bigr),
        \end{equation}
        where $\top$ denotes the transpose operation, so $\omega_\mathrm{g}$, $\delta_{\mathrm{gm}}$ and $p_\mathrm{g}=K_\mathrm{s}\delta_{\mathrm{gm}}$ depend on $p_\mathrm{l}$ only through the estimation error $e_\mathrm{p}$ and the residual $r$, which obeys $\tau_\mathrm{m}\dot r+r=\tau_\mathrm{m}\dot p_\mathrm{l}$, $r(t_0)=0$, so that $|r(t)|\le\tau_\mathrm{m}\sup_t|\dot p_\mathrm{l}|$, where $\sup$ denotes the supremum;
        \item [(\romannum{2})] if $e_\mathrm{p}=0$, i.e., $\hat p_\mathrm{l}=p_\mathrm{l}$, then for all $t\ge t_0$
        \begin{equation}\label{eq:derivative_identity}
        \mathbf{x}(t)=-\tau_\mathrm{m}\,\dot{\mathbf{x}}^\mathrm{o}(t)+e^{A(t-t_0)}\bigl(\mathbf{x}(t_0)+\tau_\mathrm{m}\,\dot{\mathbf{x}}^\mathrm{o}(t_0)\bigr),
        \end{equation}
        where $\mathbf{x}:=[\omega_\mathrm{g}~\delta_{\mathrm{gm}}~\rho_\mathrm{m}']^\top$ and $\mathbf{x}^\mathrm{o}$ is the trajectory of~\eqref{eq:imprint_mdc} without disturbance rejection, i.e., $p^\mathrm{ref}_\mathrm{m}=0$, under the same load. Furthermore, the exponential term in~\eqref{eq:derivative_identity} decays;
        \item [(\romannum{3})] for all $t\ge t_0$, with $\mathbf{x}$ as in~(\romannum{2}), $b$ as in~\eqref{eq:A_sys} and $\mathbf{e}_2=[0~1~0]^\top$,
        \begin{equation}\label{eq:pg_bound}
        \begin{split}
        |p_\mathrm{g}(t)|\le{}&K_\mathrm{s}\bigl|\mathbf{e}_2^\top e^{A(t-t_0)}\mathbf{x}(t_0)\bigr|+\gamma_{p_\mathrm{g}}\sup_{[t_0,t]}|e_\mathrm{p}-r|,
        \end{split}
        \end{equation}
        where $\gamma_{p_\mathrm{g}}:=\int_0^\infty\bigl|K_\mathrm{s}\,\mathbf{e}_2^\top e^{As}b\bigr|\,\mathrm{d}s<\infty$ is the peak-to-peak gain from $e_\mathrm{p}-r$ to $p_\mathrm{g}$.
    \end{enumerate}
\end{theorem}
\begin{proof}
    See Appendix~\ref{app;disturb_reject} for the proof.
\end{proof}
Through the equivalence of active-power-based frequency controls~\cite{darco_equivalence_2014}, Theorem~\ref{thm:dist_rej} also applies to any GFM whose active-power channel reduces to~\eqref{eq:droop}--\eqref{eq:power_dyn}, including virtual synchronous machines.
Regarding the disturbance rejection technique of Theorem~\ref{thm:dist_rej}, we make the following observations:
\begin{enumerate}
\item [($\mathscr{O}_1$)] Under~\eqref{eq:control_GFM} and perfect load estimation, i.e., $\hat{p}_\mathrm{l}=p_\mathrm{l}$, any sustained change in load will not be seen by the grid-side parameters: when the load settles, $\dot{\mathbf{x}}^\mathrm{o}\to\mathbf{0}$, so, by~\eqref{eq:derivative_identity}, $\mathbf{x}\to\mathbf{0}$.
\item [($\mathscr{O}_2$)] If $e_\mathrm{p}=0$, only $r(t)$ remains as the forcing function in~\eqref{eq:closed_exact}, with $|r(t)|\le\tau_\mathrm{m}\sup_t|\dot p_\mathrm{l}|$. Thus, $\tau_\mathrm{m}$ can be chosen for an acceptable $|r(t)|$. However, $\tau_\mathrm{m}$ is lower-bounded by hierarchical control edicts, which require the primary control of the GFM IBR to be much slower than its inner voltage and current loops. Hence, $|r(t)|$ cannot be arbitrarily small under~\eqref{eq:control_GFM}.
As estimation is not perfect, both $e_\mathrm{p}$ and $r$ appear as forcing functions in~\eqref{eq:closed_exact}.
\item [($\mathscr{O}_3$)] By~\eqref{eq:pg_bound}, $\gamma_{p_\mathrm{g}}$ and $\sup|e_\mathrm{p}-r|$ set the peak of $p_\mathrm{g}$; for a desired peak, $\tau_\mathrm{m},n_\mathrm{m}$ can be chosen to lower $\gamma_{p_\mathrm{g}}$.
\end{enumerate}

Next, we discuss the modification of the disturbance rejection technique of Theorem~\ref{thm:dist_rej} to accommodate the total load, $P_\mathrm{l}$, and partial disturbance rejection.
\begin{remark}[Setpoint and operating point]\label{rmk:control law}
The setpoint $P^\mathrm{ref}_\mathrm{m,0}$ of the total reference $P^\mathrm{ref}_\mathrm{m}=P^\mathrm{ref}_\mathrm{m,0}+p^\mathrm{ref}_\mathrm{m}$ fixes the steady-state operating point, $P_\mathrm{g,0}=P_\mathrm{l,0}-P^\mathrm{ref}_\mathrm{m,0}$, by~\eqref{eq:power_modes} and~\eqref{eq:droop}--\eqref{eq:power_dyn}. With $P^\mathrm{ref}_\mathrm{m,0}=P_\mathrm{l,0}$, the MDC serves its whole operating load, $P_\mathrm{g,0}=0$. With the estimate $\hat{p}_\mathrm{l}$ of the load variation, per~\eqref{eq:control_GFM}, the total reference becomes
\begin{equation}\label{eq:control_GFM_LS}
P^\mathrm{ref}_\mathrm{m}=P_\mathrm{l,0}+\hat p_\mathrm{l}=\hat P_\mathrm{l},
\end{equation}
where $\hat P_\mathrm{l}:=P_\mathrm{l,0}+\hat p_\mathrm{l}$ is the estimate of the total load, which we use for the implementation of the disturbance rejection technique. As $P_\mathrm{l,0}$ is constant and therefore assumed to be known, $e_\mathrm{p}=p_\mathrm{l}-\hat p_\mathrm{l}=P_\mathrm{l}-\hat P_\mathrm{l}$.
\end{remark}

\begin{remark}[Partial disturbance rejection]\label{rmk:partial_dist_rejection}
Let $k_\mathrm{c}\in(0,1]$ be the fraction of the IT load, $P_\mathrm{gpu}$, that the MDC serves during the grid-connected mode, i.e., $P^\mathrm{ref}_\mathrm{m,0}=P_0+k_\mathrm{c}P_\mathrm{gpu,0}$ and $p^\mathrm{ref}_\mathrm{m}=k_\mathrm{c}\hat p_\mathrm{l}$, so that $P^\mathrm{ref}_\mathrm{m}=P_0+k_\mathrm{c}(\hat P_\mathrm{l}-P_0)$, which reduces to~\eqref{eq:control_GFM_LS} for $k_\mathrm{c}=1$, and the forcing of~\eqref{eq:imprint_mdc} becomes
\begin{equation}\label{eq:partial_forcing}
p^\mathrm{f}_\mathrm{l}-p^\mathrm{ref}_\mathrm{m}=e^\mathrm{eff}_\mathrm{p}-r,\quad e^\mathrm{eff}_\mathrm{p}:=(1-k_\mathrm{c})p_\mathrm{l}+k_\mathrm{c}e_\mathrm{p},
\end{equation}
so~\eqref{eq:closed_exact} and Theorem~\ref{thm:dist_rej} hold with the effective estimation error $e^\mathrm{eff}_\mathrm{p}$ in place of $e_\mathrm{p}$. If $\hat p_\mathrm{l}=p_\mathrm{l}$, the steady-state analysis of~\eqref{eq:closed_exact} gives $p_\mathrm{g}=\frac{n_\mathrm{m}D_\mathrm{g}}{1+n_\mathrm{m}D_\mathrm{g}}(1-k_\mathrm{c})p_\mathrm{l}$, which, with $P_\mathrm{g,0}=(1-k_\mathrm{c})P_\mathrm{gpu,0}$, yields $P_\mathrm{g}\approx(1-k_\mathrm{c})(P_\mathrm{l}-P_0)$ for $n_\mathrm{m}D_\mathrm{g}\gg1$.
\end{remark}

\subsection{Enhancement in Resynchronization Performance}\label{subsec:resynch_sol}
As noted in Section~\ref{subsec:resynch_problem}, $\delta V_\mathrm{m}$ and $\delta\omega_\mathrm{m}$ in~\eqref{eq:resynch_delta} may violate the resynchronization conditions per~\cite{IEEE1547-2018}, because the GFM IBR, without control intervention, has to deliver all the power required by the DCL during resynchronization.
We propose a technique in which the estimate $\hat{P}_\mathrm{l}$ (see~\eqref{eq:control_GFM_LS}) can be used to mitigate that problem. If we use the UPS and set $P^\mathrm{ref}_\mathrm{u}=\hat{P}_\mathrm{l}$, then, using~\eqref{eq:power_ups}, we have
\begin{equation}
    \tau_\mathrm{u}\dot{P}_\mathrm{u} + P_\mathrm{u} = \hat{P}_\mathrm{l} \label{eq:power_ups_novel},
\end{equation}
and since the control bandwidth of the UPS is high, the tracking is almost immediate. As the UPS serves the DCL, the GFM IBR can meet the resynchronization conditions, since $\delta V_\mathrm{m}$ and $\delta\omega_\mathrm{m}$ in~\eqref{eq:resynch_delta} become negligible.

\subsection{Load Estimator Design}\label{subsec:load_est_theory}
Thus far, it has been shown that $\hat{P}_\mathrm{l}$ can solve the problems in Sections~\ref{subsec: on_grid_problem} and~\ref{subsec:resynch_problem}, related respectively to the grid-connected and resynchronization modes of the MDC, as shown in Sections~\ref{subsec: on_grid_sol} and~\ref{subsec:resynch_sol}. Now, we want to design the load estimator that generates $\hat{P}_\mathrm{l}$, where
\begin{equation}\label{eq:est_def}
      \hat{P}_\mathrm{l}= \mathcal{F}_\mathrm{est}(\rho_\mathrm{l}, \Theta^\star),
\end{equation}
such that $\mathcal{F}_\mathrm{est}(\cdot)$ is described by the set of estimator parameters $\Theta^\star$ and the input signal $\rho_\mathrm{l}$. The design of the load estimator is equivalent to obtaining $\Theta^\star$ such that
\begin{equation}
     \Theta^\star:= \arg\min_{\Theta} \mathcal{L}_\mathrm{est}(P_\mathrm{l}(t<T),\Theta),
\end{equation}
where $\mathcal{L}_\mathrm{est}(\cdot)$ is a loss function and $T$ is the present instant.
We present two approaches for designing $\mathcal{F}_\mathrm{est}(\cdot)$ next.

\subsubsection{Analytical Load Estimator}\label{subsubsec: analytic}
We can fit a polynomial with dynamically varying coefficients~\cite{Luenberger} to the most recent window of load data, where the polynomial instantiates $\mathcal{F}_\mathrm{est}(\cdot)$ in~\eqref{eq:est_def}. To that end, we establish Lemma~\ref{lemma:analytical_pred}.
\begin{lemma}\label{lemma:analytical_pred}
    Let $T$ be the present instant and $T^-=T-h$ the instant of the most recent observation, where  $0<h\ll T_\mathrm{w}$ is fixed. Consider that $P_\mathrm{l}(t)$ is observed over the sliding window $T-T_\mathrm{w}\leq t\leq T^-$, where $T_\mathrm{w}>0$ is fixed and $T\geq T_\mathrm{w}$. Then, $P_\mathrm{l}(T)$ can be predicted by fitting, over this window, an $(n-1)$-th degree polynomial of the form:
    \begin{equation}\label{eq:est_analytical}
        \hat{P}_\mathrm{l}(T,t)= \mathcal{F}_\mathrm{A}(a_i, \tau)=\sum_{i=1}^n a_i(T)\tau^{i-1},~\tau=T-t,
    \end{equation}
   where $a_i(T), i=1,\cdots,n$, are obtained to minimize
    \begin{equation}\label{eq:analytical_cost}
       \mathcal{L}_\mathrm{A}(T)= \int_{T-T_\mathrm{w}}^{T^-} [P_\mathrm{l}(t) - \hat{P}_\mathrm{l}(T,t)]^2 \mathrm{d}t,
    \end{equation}
and evaluating it at $t=T$, i.e., at $\tau=0$, which gives the prediction $\hat{P}_\mathrm{l}(T,T)=a_1(T)$. The coefficients of the polynomial~\eqref{eq:est_analytical} are updated dynamically using:
\begin{equation}\label{eq:analytic_coeff}
         \begin{bmatrix}
            \left(\frac{\mathrm{d}a_1}{\mathrm{d}T}+a_2\right)T_\mathrm{w}\\
            \left(\frac{\mathrm{d}a_2}{\mathrm{d}T}+2a_3\right)T_\mathrm{w}^2\\\vdots\\\frac{\mathrm{d}a_n}{\mathrm{d}T}T_\mathrm{w}^n
        \end{bmatrix}=\mathcal{H}^{-1}\left(e_\mathrm{A}(T)\mathbf{e}_1-e_\mathrm{w}(T)\mathbf{1}\right),
      \end{equation}
where $\mathcal{H}$ is the $n\times n$ Hilbert matrix, with entries $1/(i+j-1)$, $e_\mathrm{A}(T) = P_\mathrm{l}(T^-) -\hat{P}_\mathrm{l}(T,T^-)$ and $e_\mathrm{w}(T) = P_\mathrm{l}(T-T_\mathrm{w}) -\hat{P}_\mathrm{l}(T,T-T_\mathrm{w})$ are the fit errors at the newest and the oldest observations in the window, $\mathbf{e}_1=[1~0\cdots0]^\top$, and $\mathbf{1}$ is a column matrix of all $1$s.
\end{lemma}
\begin{proof}
See Appendix~\ref{app:analytical_est} for the proof.    \end{proof}
 Note that, in the context of~\eqref{eq:est_def}, {$\rho_\mathrm{l}=[e_\mathrm{A}(T)~e_\mathrm{w}(T)]^\top$} and $\Theta^\star=[a_1(T)\cdots a_n(T)]^\top$. {The fit, implemented as in Fig.~\ref{fig:control_architecture}$(a)$, uses only $P_\mathrm{l}(t)$ for $t\leq T^-$, as required in the definition of $\Theta^\star$.
 In implementation, $h=T_\mathrm{s}$, where $T_\mathrm{s}$ is the sampling period of the DCL measurement.
}

\subsubsection{Neural-Network-Based Load Estimator}\label{subsubsec:NN}
We now consider designing a neural-network-based load estimator~\cite{shan_feedforward_2026}, in which case we want to estimate the current value of the power demanded by the DCL using historical data.
To that end, we devise a nonlinear autoregressive (NAR) neural network $\mathcal{F}_\mathrm{N}(\cdot)$ that instantiates $\mathcal{F}_\mathrm{est}(\cdot)$ as
\begin{equation}\label{eq:NN_ff}
  \hat{P}_\mathrm{l}(k)= \mathcal{F}_\mathrm{N}\left( P_\mathrm{l}(k-1),\ldots,P_\mathrm{l}(k-d),\Gamma_\mathrm{c},\Gamma_\mathrm{a}\right),
\end{equation}
where $\Gamma_\mathrm{c}=\{W_\mathrm{i},W_\mathrm{o},b_\mathrm{i},b_\mathrm{o}\}$, $\Gamma_\mathrm{a}(\cdot)=\tanh(\cdot)$ is the activation function of the hidden layer,
$P_\mathrm{l}(k)$ denotes $P_\mathrm{l}(kT_\mathrm{s})$ with $T=k T_\mathrm{s}$, where $k$ is a positive integer, and $d$ is the number of previous samples used for the estimation of the current load. Fig.~\ref{fig:control_architecture}$(b)$ shows the implementation of this neural network. The training set (a $K\times 1$ array) can be created using recorded load data, sampled at frequency $1/T_\mathrm{s}$, and the neural network is trained to tune $\Gamma_\mathrm{c}$ to minimize the mean square error (MSE), $\mathcal{L}_\mathrm{N}(\Gamma_\mathrm{c})$, given by
\begin{equation}\label{eq:MSE}
  \mathcal{L}_\mathrm{N}(\Gamma_\mathrm{c}) \;=\; \frac{1}{K-d}\sum_{k=d+1}^{K}\big(P_\mathrm{l}(k) - \hat{P}_\mathrm{l}(k)\big)^2.
 \end{equation}
Note that, in the context of~\eqref{eq:est_def}, $\rho_\mathrm{l}=[P_\mathrm{l}(k-1)\cdots P_\mathrm{l}(k-d)]^\top$ and $\Theta^\star=\Gamma_\mathrm{c}$.

\subsection{Overall Implementation of Control Framework}\label{subsec:control_implementation}
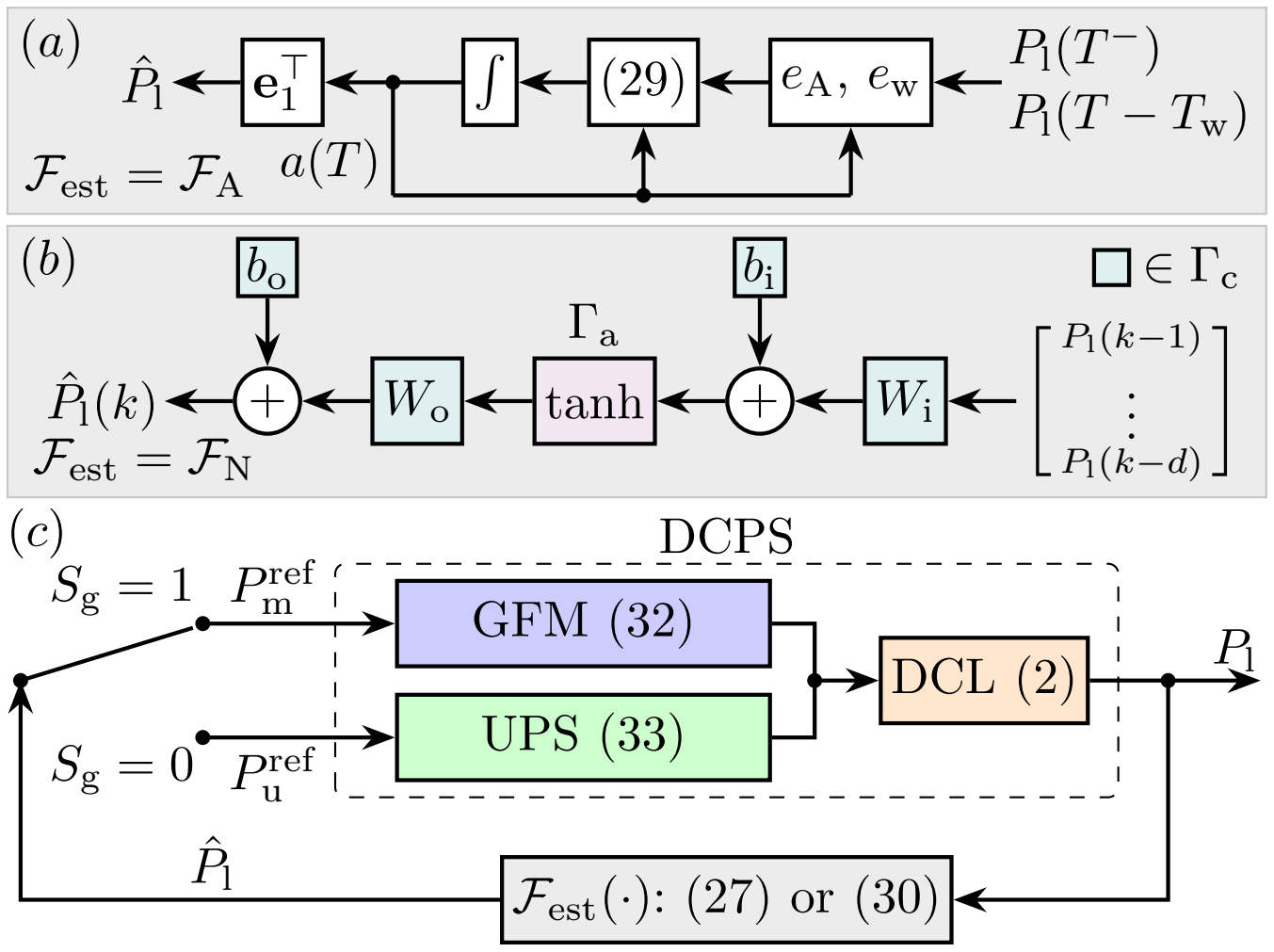
\begin{figure}[!t]
\centering
\tikzset{
  estbox/.style={rectangle, draw, thick, minimum height=0.6cm, align=center, inner sep=2pt, fill=white},
  estsum/.style={circle, draw, thick, inner sep=1pt, fill=white},
  estarrow/.style={-Stealth, thick}
}
{\setlength{\fboxsep}{2pt}\fcolorbox{gray!45}{gray!15}{\begin{minipage}{\dimexpr\linewidth-2\fboxsep-2\fboxrule\relax}%
\begin{subfigure}{\linewidth}
\centering
\makebox[0pt][l]{\raisebox{-\height}{$(a)$}}\hfill
\begin{tikzpicture}[baseline=(current bounding box.north), node distance=0.48cm]
\node[inner sep=1pt, align=left] (in) {$P_\mathrm{l}(T^-)$\\[1pt]$P_\mathrm{l}(T-T_\mathrm{w})$};
\node[estbox, left=of in] (err) {$e_\mathrm{A}$, $e_\mathrm{w}$};
\node[estbox, left=of err] (upd) {\eqref{eq:analytic_coeff}};
\node[estbox, left=of upd] (int) {$\int$};
\coordinate[left=0.48cm of int] (tap);
\node[estbox, left=0.48cm of tap] (sel) {$\mathbf{e}_1^\top$};
\node[inner sep=1pt, left=of sel] (out) {$\hat{P}_\mathrm{l}$};
\draw[estarrow] (in) -- (err);
\draw[estarrow] (err) -- (upd);
\draw[estarrow] (upd) -- (int);
\draw[thick] (int) -- (tap);
\fill (tap) circle (1.5pt);
\draw[estarrow] (tap) -- (sel);
\coordinate (fb) at ($(tap|-upd.south)+(0,-0.48)$);
\draw[thick] (tap) -- node[left, pos=0.72, inner sep=2pt] {$a(T)$} (fb);
\draw[thick] (fb) -- (fb-|err.south);
\draw[estarrow] (fb-|upd.south) -- (upd.south);
\draw[estarrow] (fb-|err.south) -- (err.south);
\fill (fb-|upd.south) circle (1.5pt);
\draw[estarrow] (sel) -- (out);
\node[anchor=south west, inner sep=1pt, xshift=-0.68cm] at (current bounding box.south west) {$\mathcal{F}_\mathrm{est}=\mathcal{F}_\mathrm{A}$};
\end{tikzpicture}
\end{subfigure}
\end{minipage}}}\\[2pt]
{\setlength{\fboxsep}{2pt}\fcolorbox{gray!45}{gray!15}{\begin{minipage}{\dimexpr\linewidth-2\fboxsep-2\fboxrule\relax}%
\begin{subfigure}{\linewidth}
\centering
\makebox[0pt][l]{\raisebox{-\height}{$(b)$}}\hfill
\begin{tikzpicture}[baseline=(current bounding box.north), node distance=0.48cm]
\node[inner sep=1pt] (in) {$\left[\begin{smallmatrix} P_\mathrm{l}(k-1) \\ \vdots\\ P_\mathrm{l}(k-d) \end{smallmatrix}\right]$};
\node[estbox, fill=teal!12, left=of in] (Wi) {$W_\mathrm{i}$};
\node[estsum, left=of Wi] (s1) {$+$};
\node[draw, thick, fill=teal!12, inner sep=1.5pt, above=0.48cm of s1] (bi) {$b_\mathrm{i}$};
\node[estbox, fill=violet!10, left=of s1] (act) {$\tanh$};
\node[above=1pt of act, inner sep=1pt] {$\Gamma_\mathrm{a}$};
\node[estbox, fill=teal!12, left=of act] (Wo) {$W_\mathrm{o}$};
\node[estsum, left=of Wo] (s2) {$+$};
\node[draw, thick, fill=teal!12, inner sep=1.5pt, above=0.48cm of s2] (bo) {$b_\mathrm{o}$};
\node[inner sep=1pt, left=of s2] (out) {$\hat{P}_\mathrm{l}(k)$};
\draw[estarrow] (in) -- (Wi);
\draw[estarrow] (Wi) -- (s1);
\draw[estarrow] (bi) -- (s1);
\draw[estarrow] (s1) -- (act);
\draw[estarrow] (act) -- (Wo);
\draw[estarrow] (Wo) -- (s2);
\draw[estarrow] (bo) -- (s2);
\draw[estarrow] (s2) -- (out);
\node[draw, thick, fill=teal!12, minimum size=7pt, inner sep=0pt] (key) at ($(in.north east|-bi.center)+(-0.95,0)$) {};
\node[right=1pt of key, inner sep=1pt] {$\in\Gamma_\mathrm{c}$};
\node[anchor=south west, inner sep=1pt, xshift=-0.1cm] at (current bounding box.south west) {$\mathcal{F}_\mathrm{est}=\mathcal{F}_\mathrm{N}$};
\end{tikzpicture}\hfill\null
\end{subfigure}
\end{minipage}}}\\[2pt]
\begin{subfigure}{\linewidth}
\centering
\makebox[0pt][l]{\raisebox{-\height}{$(c)$}}\hfill
\begin{tikzpicture}[baseline=(current bounding box.north),
  box/.style={rectangle, draw, thick, minimum height=0.6cm, align=center, inner sep=2pt},
  greenbox/.style={box, fill=green!20},
  bluebox/.style={box, fill=blue!20},
  loadbox/.style={box, fill=orange!20},
  controller/.style={box, fill=white},
  arrow/.style={-Stealth, thick},
  line/.style={thick}
]
\node[bluebox, minimum width=2.62cm]  (gfm) at (0,0.4)  {GFM~\eqref{eq:GFM_control}};
\node[greenbox, minimum width=2.62cm] (ups) at (0,-0.4) {UPS~\eqref{eq:UPS_control}};
\coordinate (pcc) at ($(gfm.east|-0,0)+(0.3,0)$);
\node[loadbox, anchor=west] (dcl) at ($(pcc)+(0.45,0)$) {DCL~\eqref{eq:power_gpu}};
\draw[line] (gfm.east) -| (pcc);
\draw[line] (ups.east) -| (pcc);
\fill (pcc) circle (1.5pt);
\draw[arrow] (pcc) -- (dcl.west);
\coordinate (fSW) at ($(ups.west|-0,-0.82)+(-0.42,0)$);
\coordinate (fNE) at ($(dcl.east|-0,0.82)+(0.2,0)$);
\draw[dashed, rounded corners=2pt] (fSW) rectangle (fNE);
\node[above, inner sep=2pt] at ($(fSW|-fNE)!0.5!(fNE)$) {DCPS};
\node[controller, fill=gray!15] (E) at ($(fSW)!0.5!(fNE|-fSW)+(0,-0.72)$)
     {$\mathcal{F}_\mathrm{est}(\cdot)$:~\eqref{eq:est_analytical} or~\eqref{eq:NN_ff}};
\coordinate (t1)   at ($(gfm.west)+(-1.35,0)$);
\coordinate (t2)   at ($(ups.west)+(-1.35,0)$);
\coordinate (pole) at ($(t1)!0.5!(t2)+(-1.28,0)$);
\fill (t1) circle (1.5pt) node[anchor=south east, inner sep=1.5pt] {$S_\mathrm{g}=1$};
\fill (t2) circle (1.5pt) node[anchor=north east, inner sep=1.5pt] {$S_\mathrm{g}=0$};
\fill (pole) circle (1.5pt);
\draw[line] (pole) -- ($(t1)+(-0.07,-0.03)$);
\draw[arrow] (t1) -- node[above, inner sep=1.5pt, xshift=-5pt] {$P^\mathrm{ref}_\mathrm{m}$} (gfm.west);
\draw[arrow] (t2) -- node[below, inner sep=1.5pt, xshift=-5pt] {$P^\mathrm{ref}_\mathrm{u}$} (ups.west);
\draw[arrow] (E.west) -| node[pos=0.3, above, inner sep=1.5pt] {$\hat{P}_\mathrm{l}$} (pole);
\coordinate (tap) at ($(fNE|-0,0)+(0.35,0)$);
\draw[arrow] (dcl.east) -- ($(tap)+(0.65,0)$) node[pos=0.85, above, inner sep=1.5pt] {$P_\mathrm{l}$};
\fill (tap) circle (1.5pt);
\draw[arrow] (tap) |- (E.east);
\end{tikzpicture}\hfill\null
\end{subfigure}
\caption{$(a)$ Implementation of $\mathcal{F}_\mathrm{A}(\cdot)$ per Lemma~\ref{lemma:analytical_pred}, with $\hat{P}_\mathrm{l}(T,T)=a_1(T)$. $(b)$ Implementation of $\mathcal{F}_\mathrm{N}(\cdot)$ per~\eqref{eq:NN_ff}, where $W_\mathrm{i}\in \mathbb{R}^{n_\mathrm{h}\times d}$, $b_\mathrm{i}\in \mathbb{R}^{n_\mathrm{h}}$, $W_\mathrm{o}\in \mathbb{R}^{1\times n_\mathrm{h}}$, $b_\mathrm{o}\in \mathbb{R}$, and $n_\mathrm{h}$ is the hidden-layer dimension; the output layer is linear. $(c)$ Control architecture of the MDC in Fig.~\ref{fig:data center_main}, implemented within the SC, which sends $\hat{P}_\mathrm{l}$ to the GFM IBR when $S_\mathrm{g}=1$, and to the UPS when $S_\mathrm{g}=0$; $\mathcal{F}_\mathrm{est}(\cdot)$ is $\mathcal{F}_\mathrm{A}(\cdot)$ or $\mathcal{F}_\mathrm{N}(\cdot)$.}
\label{fig:control_architecture}
\end{figure}

Based on the discussion so far, and using~\eqref{eq:droop}--\eqref{eq:power_dyn}, the complete droop law of the GFM IBR, in the Laplace domain, is given by
{\begin{equation}\label{eq:GFM_control}
    \Omega_\mathrm{m}=\Omega_\mathrm{s}-n_\mathrm{m}\left(\frac{P_\mathrm{m}}{\tau_\mathrm{m}s+1}-P^\mathrm{ref}_\mathrm{m}\right),~
    P^\mathrm{ref}_\mathrm{m}=S_\mathrm{g}(P_0+k_\mathrm{c}\hat{P}_\mathrm{gpu}),
\end{equation}}
where $\Omega_\mathrm{s}$ is the rated frequency of the power system, $\Omega_\mathrm{m}$ is the frequency of the GFM IBR, which provides the compensation during $S_\mathrm{g}=1$ through the signal $P^\mathrm{ref}_\mathrm{m}$, and $\hat{P}_\mathrm{l}$ is generated by~\eqref{eq:est_analytical} or~\eqref{eq:NN_ff}. In $P^\mathrm{ref}_\mathrm{m}$, $\hat{P}_\mathrm{gpu}:=\hat{P}_\mathrm{l}-P_0$ is the estimate of the IT load, and $k_\mathrm{c}\in(0,1]$ governs the fraction of it compensated by the GFM IBR; per Remark~\ref{rmk:partial_dist_rejection}, this is the setpoint $P^\mathrm{ref}_\mathrm{m,0}=P_0+k_\mathrm{c}P_\mathrm{gpu,0}$ together with the control law $p^\mathrm{ref}_\mathrm{m}=k_\mathrm{c}\hat p_\mathrm{l}$.
In the resynchronization mode, using~\eqref{eq:power_ups_novel}, we write for the UPS control:
{\begin{equation}\label{eq:UPS_control}
    P_\mathrm{u}= \frac{1}{\tau_\mathrm{u}s+1}P^\mathrm{ref}_\mathrm{u},~P^\mathrm{ref}_\mathrm{u}= (1-S_\mathrm{g})\hat{P}_\mathrm{l}.
\end{equation}}
Furthermore, under the proposed control architecture, \eqref{eq:power_modes} with the UPS term takes the form
\begin{equation}\label{eq:power_mode_new}
P_\mathrm{l}= S_\mathrm{g}P_\mathrm{g}+P_\mathrm{m}+ (1-S_\mathrm{g})P_\mathrm{u}.
\end{equation}
In~\eqref{eq:power_mode_new}, during the resynchronization mode ($S_\mathrm{g}=0$), since $P_\mathrm{u}\approx \hat{P}_\mathrm{l}$ and $\hat{P}_\mathrm{l}\approx P_\mathrm{l}$ are ensured by the proposed control technique, we have $P_\mathrm{m}\approx 0$, which, per Section~\ref{subsec:resynch_sol}, renders $\delta V_\mathrm{m}$ and $\delta\omega_\mathrm{m}$ in~\eqref{eq:resynch_delta} negligible.
The overall control of the DCPS is shown in Fig.~\ref{fig:control_architecture}$(c)$. As $\hat P_\mathrm{l}$ enters only as a feedforward through the power references, the technique applies to any GFM and UPS that accept a power reference, which facilitates a resource-agnostic implementation.

\section{Case Studies}\label{sec:results}
We validate the analysis and control framework developed thus far, for the system in Fig.~\ref{fig:data center_main}, through various case studies performed in EMT simulation (MATLAB/Simulink) and in real time (OPAL-RT/RT-LAB).

\subsection{Performance of Estimators}\label{subsec:est_perf}
\begin{figure}
    \centering
    \includegraphics[width=1\linewidth]{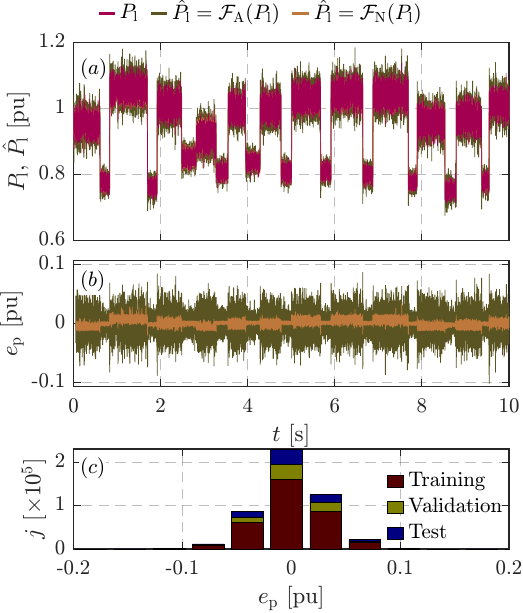}
    \caption{Estimation of the DCL in~\eqref{eq:DCL_specific} by $\mathcal{F}_\mathrm{A}(\cdot)$ in~\eqref{eq:est_analytical} ($n=8$, $T_\mathrm{w}=6~[\mathrm{ms}]$) and $\mathcal{F}_\mathrm{N}(\cdot)$ in~\eqref{eq:NN_ff} ($d=3$, $n_\mathrm{h}=10$), both executed at a $10~[\mu\mathrm{s}]$ step: $(a)$ $P_\mathrm{l}$ and its estimates $\hat{P}_\mathrm{l}$; $(b)$ estimation error $e_\mathrm{p}=P_\mathrm{l}-\hat{P}_\mathrm{l}$, with RMS over $1\leq t~[\mathrm{s}]\leq10$ of $0.017~[\mathrm{pu}]$ for $\mathcal{F}_\mathrm{A}(\cdot)$ and $0.005~[\mathrm{pu}]$ for $\mathcal{F}_\mathrm{N}(\cdot)$; $(c)$ histogram of $e_\mathrm{p}$ of $\mathcal{F}_\mathrm{N}(\cdot)$, trained open loop (Levenberg--Marquardt, \texttt{Deep Learning Toolbox}) on $480{,}000$ samples from $12$ runs of $20~[\mathrm{s}]$ at $0.5~[\mathrm{ms}]$, split $70/15/15\%$ into training, validation and test sets; $j$ is the number of samples per bin, and over $99\%$ of the samples lie within about $\pm0.09~[\mathrm{pu}]$. Powers are in $[\mathrm{pu}]$ on the $70~[\mathrm{MW}]$ base: $P_\mathrm{gpu,0}=0.71~[\mathrm{pu}]$, $P_0=0.29~[\mathrm{pu}]$ and $P_\mathrm{l,0}=1~[\mathrm{pu}]$; $P_\mathrm{gpu}$ is linearly interpolated between samples $0.5~[\mathrm{ms}]$ apart.}
    \label{fig:pred_comp}
\end{figure}

Consider that the DCL in~\eqref{eq:power_gpu} follows the stochastic model of~\cite[$(1)$--$(5)$]{ko_wide-area_2025} (with the training-workload parameters of~\cite[Table~I]{ko_wide-area_2025}); in the $i$-th AI compute cycle,
 \begin{equation}\label{eq:DCL_specific}
     P_{\mathrm{l},i}(t)=\begin{cases}
         P_0+{P}_\mathrm{gpu,0}(1+\overline{\Delta}_i+\overline{\eta}(t))\,\textrm{for}\,\overline{t}_i=\frac{\zeta_i}{f_{\mathrm{gpu}}(1+\xi_i)},\\
          P_0+{P}_\mathrm{gpu,0}(1-\underline{\Delta}_i+\underline{\eta}(t))\,\textrm{for}\,\underline{t}_i=\frac{1-\zeta_i}{f_{\mathrm{gpu}}(1+\xi_i)},
     \end{cases}
 \end{equation}
where $\overline{t}_i$ and $\underline{t}_i$ are the durations of the high and low computational burdens, $\zeta_i \sim \mathcal{U}(\underline{\zeta}, \overline{\zeta})$ is the high-intensity fraction, $f_{\mathrm{gpu}}~[\mathrm{Hz}]\sim \mathcal{U}(0.5, 1.5)$, $\xi_i \sim \mathcal{N}(0, \sigma_{\xi}^2)$ is a random perturbation, $\overline{\Delta}_i\!\sim\!\mathcal{N}(0,\sigma_\Delta^2)$ and $\underline{\Delta}_i\!\sim\!\mathcal{N}(\mu_\Delta,\sigma_\Delta^2)$ are the slow, inter-iteration baseline shifts, and $\overline{\eta}(t)\!\sim\!\mathcal{N}(0,\sigma_{\overline{\eta}}^2)$, $\underline{\eta}(t)\!\sim\!\mathcal{N}(0,\sigma_{\underline{\eta}}^2)$ are the fast, intra-phase fluctuations. Consistent with~\eqref{eq:power_gpu}, $P_\mathrm{l,0}=P_0+{P}_\mathrm{gpu,0}$ and $p_\mathrm{l}=P_{\mathrm{l},i}(t)-P_\mathrm{l,0}$.
Leveraging this model of the DCL, we synthesize the estimators $\mathcal{F}_\mathrm{A}$ and $\mathcal{F}_\mathrm{N}$ as described in Section~\ref{subsec:load_est_theory}. In particular, $\mathcal{F}_\mathrm{A}$ is obtained from Lemma~\ref{lemma:analytical_pred} and applied to the load generated by~\eqref{eq:DCL_specific}, and $\mathcal{F}_\mathrm{N}$ is synthesized by training the neural network associated with it, per~\eqref{eq:NN_ff}, on multiple iterations of~\eqref{eq:DCL_specific}. The performance of these estimators is presented in Fig.~\ref{fig:pred_comp}$(a)$--$(b)$. We note that $\mathcal{F}_\mathrm{N}$ gives a lower error than $\mathcal{F}_\mathrm{A}$. This lower error is not due to overfitting: the error of $\mathcal{F}_\mathrm{N}$ is distributed nearly identically on its training, validation and test sets (Fig.~\ref{fig:pred_comp}$(c)$). Overall, we note that although $\mathcal{F}_\mathrm{N}$ requires the training of a neural network, it performs better than $\mathcal{F}_\mathrm{A}$. However, in both cases, the performance depends on design choices: $n,T_\mathrm{w}$ for $\mathcal{F}_\mathrm{A}$ per~\eqref{eq:est_analytical}, and $\Gamma_\mathrm{a}, d$ for $\mathcal{F}_\mathrm{N}$ per~\eqref{eq:NN_ff}. Both estimators synthesized here are applied in Sections~\ref{subsec:EMT} and~\ref{subsec:HIL}.

\subsection{EMT Simulation}\label{subsec:EMT}
The EMT model is in $[\mathrm{pu}]$ on a $70~[\mathrm{MW}]$, $23~[\mathrm{kV}]$ base (adapted from~\cite{vaidhynathan_vulcan_2025}): $P_\mathrm{gpu,0}=50~[\mathrm{MW}]=0.71~[\mathrm{pu}]$ of IT load and $P_0=20~[\mathrm{MW}]=0.29~[\mathrm{pu}]$ of cooling load (modeled as constant impedance load), so that $P_\mathrm{l,0}=1~[\mathrm{pu}]$. We study three cases in this setting: Case~1, without compensation of the load variation ($p^\mathrm{ref}_\mathrm{m}=0$); Case~2, with $\hat{P}_\mathrm{l}$ from the analytical estimator $\mathcal{F}_\mathrm{A}(\cdot)$ in~\eqref{eq:est_analytical}; and Case~3, with $\hat{P}_\mathrm{l}$ from the neural network $\mathcal{F}_\mathrm{N}(\cdot)$ in~\eqref{eq:NN_ff}. The grid is modeled as an infinite bus.
\subsubsection{Grid-connected Mode}\label{subsubsec:ongrid_emt}
\begin{figure}
    \centering
    \includegraphics[width=1\linewidth]{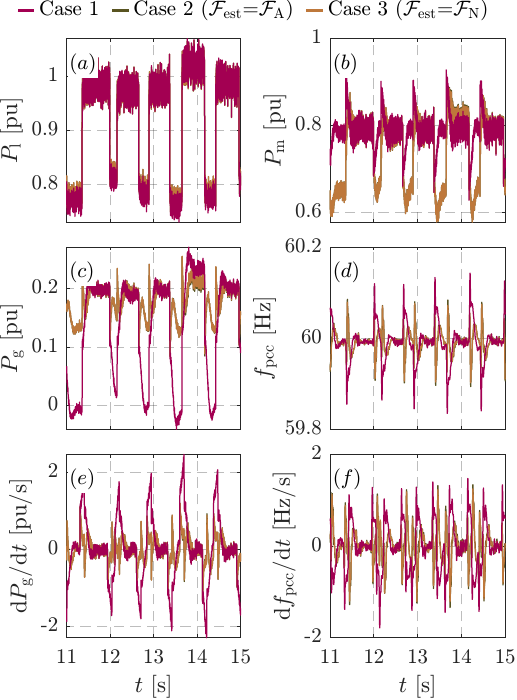}
    \caption{EMT simulation of grid-connected operation for Cases~1--3: $(a)$ $P_\mathrm{l}$, $(b)$ $P_\mathrm{m}$, $(c)$ $P_\mathrm{g}$, $(d)$ PCC frequency, $f_\mathrm{pcc}$ with $\omega_\mathrm{m}$ per~\eqref{eq:droop}, $(e)$ $\frac{\mathrm{d}P_\mathrm{g}}{\mathrm{d}t}$ and $(f)$ $\frac{\mathrm{d}f_\mathrm{pcc}}{\mathrm{d}t}$, both after a $0.1~[\mathrm{s}]$ moving average, for $11\leq t~[\mathrm{s}]\leq15$. \texttt{Simulink}, ode4, $50~[\mu\mathrm{s}]$ step, $80~[\mathrm{s}]$ run; $n_\mathrm{m} = 7.54~[\mathrm{rad/s}]$, $\tau_\mathrm{m} = 0.03~[\mathrm{s}]$, $X_\mathrm{g} = 0.173~[\mathrm{pu}]$, $\tau_{\mathrm{u}} = \frac{10^{-3}}{10\pi}~[\mathrm{s}]$, and $X_\mathrm{f} = 6.533\times 10^{-3}~[\mathrm{pu}]$ in~\eqref{eq:KVL_islanded}. $P_0$ is a constant impedance load and $P_\mathrm{gpu}$ a variable power load per~\eqref{eq:DCL_specific}. Case~1: $P^\mathrm{ref}_\mathrm{m}=P_\mathrm{l,0}=1~[\mathrm{pu}]$; Cases~2--3: $P^\mathrm{ref}_\mathrm{m}=\hat{P}_\mathrm{l}$, with $\mathcal{F}_\mathrm{A}(\cdot)$ of $n=11$, $T_\mathrm{w}=0.1~[\mathrm{s}]$ and $\mathcal{F}_\mathrm{N}(\cdot)$ executed at $50~[\mu\mathrm{s}]$ (inputs spanning $150~[\mu\mathrm{s}]$). The grid interconnection carries about $0.45$--$0.5~[\mathrm{pu}]$ of reactive power, absorbed by the GFM IBR.}
    \label{fig:on_grid_EMT}
\end{figure}

Figure~\ref{fig:on_grid_EMT} and Table~\ref{tab:grid} show the grid-connected operation of the MDC. In Case~1, the GFM IBR holds $P^\mathrm{ref}_\mathrm{m}=P^\mathrm{ref}_\mathrm{m,0}$, and thus in this uncompensated case, the variation of the DCL translates to the grid, as per~\eqref{eq:power_modes}. In contrast, with either estimator, the GFM follows the variations in the DCL closely (Fig.~\ref{fig:on_grid_EMT}$(b)$), per ($\mathscr{O}_1$). In all three cases, the grid supplies the uncompensated DCL, caused by the residual, $r(t)$, and by the error in load estimation, $e_\mathrm{p}$, per ($\mathscr{O}_2$) in Section~\ref{subsec: on_grid_sol} (Fig.~\ref{fig:on_grid_EMT}$(c)$). Furthermore, compensating the DCL variation positively affects other variables of interest from the grid operator's perspective~\cite{MISO_LLWG_Apr2026,NERC_RG_LargeLoads_2026}. In particular, the rate of change of $P_\mathrm{g}$, $\frac{\mathrm{d}P_\mathrm{g}}{\mathrm{d}t}$ (Fig.~\ref{fig:on_grid_EMT}$(e)$), the PCC frequency, $f_\mathrm{pcc}$ ($=(\Omega_\mathrm{s}+\omega_\mathrm{m})/(2\pi)$ with $\omega_\mathrm{m}$ given by~\eqref{eq:droop_dev}) and its rate of change, $\frac{\mathrm{d}f_\mathrm{pcc}}{\mathrm{d}t}$, are reduced accordingly (Fig.~\ref{fig:on_grid_EMT}$(d)$, $(f)$).
\begin{table}[!t]
\caption{Grid-connected performance of Cases~1--3 in EMT simulation, $11\leq t~[\mathrm{s}]\leq80$ (powers in $[\mathrm{pu}]$ on a $70~[\mathrm{MW}]$ base). $\Delta x=\max_t\bar{x}-\min_t\bar{x}$, where $\bar{x}$ is the moving average of $x$ over one grid period, $1/60~[\mathrm{s}]$; $\kappa=\Delta P_\mathrm{g}/\Delta P_\mathrm{l}$; $\Delta_{5\,\mathrm{s}}P_\mathrm{g}$ is the largest $\Delta P_\mathrm{g}$ over any $5~[\mathrm{s}]$ window}
\label{tab:grid}
\centering
\footnotesize
\setlength{\tabcolsep}{3pt}
\begin{tabular}{l c c c}
\hline
Metric & Case 1 & Case 2 & Case 3 \\ \hline
Mean of $P_\mathrm{g}$ $[\mathrm{pu}]$ & 0.13 & 0.18 & 0.18 \\
$\kappa=\Delta P_\mathrm{g}/\Delta P_\mathrm{l}$ & 0.99 & 0.48 & 0.49 \\
$\Delta_{5\,\mathrm{s}}P_\mathrm{g}$ $[\mathrm{pu}]$ & 0.39 & 0.17 & 0.17 \\
$\max f_\mathrm{pcc}-\min f_\mathrm{pcc}$ [mHz] & 338 & 257 & 250 \\
RMS of $\frac{\mathrm{d}f_\mathrm{pcc}}{\mathrm{d}t}$ [Hz/s] & 0.51 & 0.36 & 0.35 \\
Peak of $|\frac{\mathrm{d}f_\mathrm{pcc}}{\mathrm{d}t}|$ [Hz/s] & 2.24 & 1.70 & 1.48 \\
RMS of $\frac{\mathrm{d}P_\mathrm{g}}{\mathrm{d}t}$ $[\mathrm{pu/s}]$ & 0.77 & 0.30 & 0.31 \\
Peak of $|\frac{\mathrm{d}P_\mathrm{g}}{\mathrm{d}t}|$ $[\mathrm{pu/s}]$ & 3.13 & 1.77 & 1.77 \\
\hline
\end{tabular}
\end{table}

\subsubsection{Resynchronization Performance}\label{subsubsec:resynch_emt}
\begin{figure}
    \centering
    \includegraphics[width=1\linewidth]{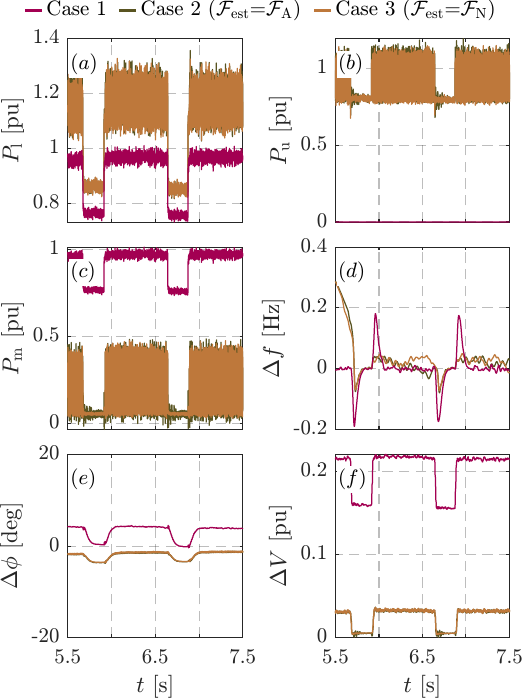}
    \caption{EMT simulation of resynchronization for Cases~1--3, $5.5\leq t~[\mathrm{s}]\leq7.5$: $(a)$ $P_\mathrm{l}$, $(b)$ $P_\mathrm{u}$, $(c)$ $P_\mathrm{m}$, and $(d)$--$(f)$ $\Delta f$, $\Delta\phi$ and $\Delta V$, the grid--PCC mismatches in frequency, phase and voltage magnitude: $\Delta f$ and $\Delta V$ as in~\eqref{eq:resynch_cond} ($\Delta V$ in $[\mathrm{pu}]$ of the nominal peak phase voltage), and $\Delta\phi=\delta_\mathrm{g}-\delta_\mathrm{m}$, the difference between the phase angles of the grid and PCC voltages, whose limit is also set by~\cite[Table~5]{IEEE1547-2018}. $S_\mathrm{g}$ opens at $t=1~[\mathrm{s}]$; in Cases~2--3, $P^\mathrm{ref}_\mathrm{u}=\hat{P}_\mathrm{l}$ from $t=4~[\mathrm{s}]$; resynchronization starts at $t=4.5~[\mathrm{s}]$, and $S_\mathrm{g}$ closes at $t=8~[\mathrm{s}]$. Parameters as in Fig.~\ref{fig:on_grid_EMT}.}
    \label{fig:resynch}
\end{figure}

Fig.~\ref{fig:resynch} and Table~\ref{tab:resynch} show resynchronization with the same technique~\cite{chakraborty2022active} in all three cases. In Cases~2 and~3, $P^\mathrm{ref}_\mathrm{u}=\hat{P}_\mathrm{l}$ (see~\eqref{eq:power_ups_novel}) is applied before resynchronization starts, so the UPS supplies the DCL (Fig.~\ref{fig:resynch}$(b)$) and the load seen by the GFM IBR is no longer rapidly varying (Fig.~\ref{fig:resynch}$(c)$). This facilitates the application of existing resynchronization techniques, e.g.,~\cite{chakraborty2022active}. In Case~1, the GFM IBR supplies the entire DCL, and the resulting $\delta V_\mathrm{m}$ (in~\eqref{eq:resynch_delta}) both lowers the power drawn by the constant impedance component of the DCL, $P_0$ (Fig.~\ref{fig:resynch}$(a)$), and keeps $\Delta V$ in~\eqref{eq:resynch_cond} outside the limit of~\cite{IEEE1547-2018} when $S_\mathrm{g}$ closes; Cases~2 and~3 meet all three limits. Since the resynchronization technique is the same, this difference is due only to the use of the UPS enabled by the load estimators, $\mathcal{F}_\mathrm{A},\mathcal{F}_\mathrm{N}$.
\begin{table}[!t]
\caption{Resynchronization performance of Cases~1--3 in the EMT simulation ($S_\mathrm{g}$ closes at $t=8~[\mathrm{s}]$; before closing: $5.5\leq t~[\mathrm{s}]\leq7.5$)}
\label{tab:resynch}
\centering
\footnotesize
\setlength{\tabcolsep}{2.5pt}
\begin{adjustbox}{max width=\columnwidth}
\begin{tabular}{l c c c c}
\hline
Metric & Limit & Case 1 & Case 2 & Case 3 \\ \hline
Mean $P_\mathrm{m}$ before closing $[\mathrm{pu}]$ & -- & 0.92 & 0.17 & 0.18 \\
Peak $|\Delta f|$ before closing [Hz] & -- & 0.19 & 0.29 & 0.29 \\ \hline
$|\Delta f|$ at closing [Hz] & $0.1$ & 0.025 & 0.006 & 0.022 \\
$|\Delta\phi|$ at closing [deg] & $10$ & 1.8 & 2.2 & 2.3 \\
$|\Delta V|^\dagger$ at closing $[\mathrm{pu}]$ & $0.03$ & 0.19 & 0.020 & 0.020 \\
Within limits of~\cite{IEEE1547-2018}? & -- & No & Yes & Yes \\
\hline
$^\dagger$$\Delta V$ in $[\mathrm{pu}]$ of the nominal peak phase voltage
\end{tabular}
\end{adjustbox}
\end{table}

\subsection{Real-Time Simulation}\label{subsec:HIL}
\begin{figure}
    \centering
    \includegraphics[width=1\linewidth]{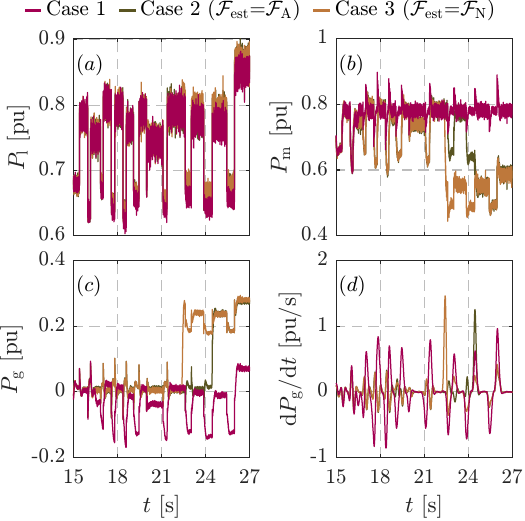}
    \caption{Real-time simulation (OPAL-RT/RT-LAB, OP5700, $50~[\mu\mathrm{s}]$ step) of grid-connected operation for Cases~1--3, $15\leq t~[\mathrm{s}]\leq27$, with the laboratory-scale parameters (powers in $[\mathrm{pu}]$ on a $75~[\mathrm{kW}]$ base, $P_\mathrm{l,0}=0.8~[\mathrm{pu}]$): $(a)$ $P_\mathrm{l}$, $(b)$ $P_\mathrm{m}$, $(c)$ $P_\mathrm{g}$, $(d)$ $\frac{\mathrm{d}P_\mathrm{g}}{\mathrm{d}t}$, after smoothing $P_\mathrm{g}$ by a Gaussian window of $0.32~[\mathrm{s}]$. With $k_\mathrm{c}=1$ in~\eqref{eq:GFM_control}, the estimators reduce the swing and the rate of change of $P_\mathrm{g}$, as in the EMT simulation (Fig.~\ref{fig:on_grid_EMT}); $k_\mathrm{c}$ then changes to $0.5$ at $t=22.4~[\mathrm{s}]$ (Case~3) and $24.5~[\mathrm{s}]$ (Case~2), after which $P_\mathrm{g}\approx0.3P_\mathrm{l}$.}
    \label{fig:on_grid_HIL}
\end{figure}

Real-time simulation, focusing on the partial compensation of the load variation, per Remark~\ref{rmk:partial_dist_rejection}, is depicted in Fig.~\ref{fig:on_grid_HIL}, for cases similar to those in Section~\ref{subsubsec:ongrid_emt}. In this case, the GFM delivers less of the IT load (Fig.~\ref{fig:on_grid_HIL}$(b)$), and $P_\mathrm{g}$ settles at $(1-k_\mathrm{c})(P_\mathrm{l}-P_0)$, about $30\%$ of the DCL (Fig.~\ref{fig:on_grid_HIL}$(c)$).

\subsection{Measured Workload and Non-Stiff Grid}\label{subsec:llama}
\begin{figure}
    \centering
    \includegraphics[width=1\linewidth]{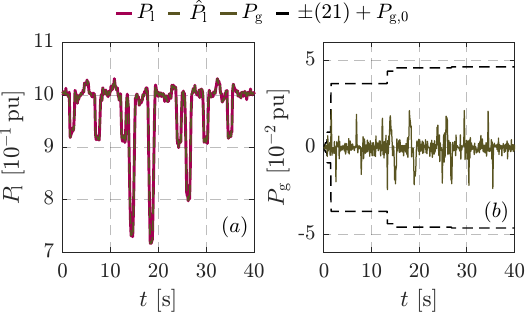}
    \caption{Model~\eqref{eq:imprint_mdc}, non-stiff grid ($M_\mathrm{g}=0.21~[\mathrm{s^2/rad}]$, $D_\mathrm{g}=0.56~[\mathrm{s/rad}]$; $K_\mathrm{s}$, $n_\mathrm{m}$, $\tau_\mathrm{m}$ as in EMT), Llama-3 GPU load ($0.1~[\mathrm{s}]$ samples interpolated to $T_\mathrm{s}=50~[\mu\mathrm{s}]$, scaled to $P_\mathrm{gpu,0}$), $[\mathrm{pu}]$ on $70~[\mathrm{MW}]$: $(a)$ $P_\mathrm{l}$, $\hat P_\mathrm{l}$ by $\mathcal{F}_\mathrm{A}$ ($n=3$, $T_\mathrm{w}=6~[\mathrm{ms}]$); $(b)$ $P_\mathrm{g}$, and $\pm$\eqref{eq:pg_bound}$+P_\mathrm{g,0}$ ($P_\mathrm{g,0}=0$, $\gamma_{p_\mathrm{g}}=2.19$, $\mathbf{x}(t_0)=0$). $|p_\mathrm{g}|\leq0.024~[\mathrm{pu}]$ with $\mathcal{F}_\mathrm{A}$, compared to $0.26$ with $p^\mathrm{ref}_\mathrm{m}=0$; $e_\mathrm{p}\approx0$, so $r$ sets the bound, as in ($\mathscr{O}_2$).}
    \label{fig:llama_bound}
\end{figure}

In this case study, we analyze the grid--MDC interaction with a non-stiff grid and a realistic workload profile, i.e., $P_\mathrm{gpu}$ in~\eqref{eq:DCL_var}. In particular, we study, in~\texttt{MATLAB}, the $70~[\mathrm{MW}]$ MDC running Llama-3 inference~\cite{vercellino2026dataset} aided by the load estimator $\mathcal{F}_\mathrm{A}$ (per~\eqref{eq:est_analytical}), connected to a $700~[\mathrm{MW}]$ grid. We observe from Fig.~\ref{fig:llama_bound} that the grid power follows the bound on $P_\mathrm{g}$ developed in~\eqref{eq:pg_bound}, which is set by the residual $r(t)$ and the estimation error $e_\mathrm{p}(t)$, per ($\mathscr{O}_3$).

\section{Conclusion \& Future Work}\label{sec:conclusion}
In this paper, we analyze two issues regarding the load variation of MDCs associated with AI workloads: the first is its effect on the grid--MDC interaction when the MDC is on the grid, and the second is its effect on the resynchronization of the MDC when it is islanded. This analysis is then used to develop load estimators, designed in a data-driven manner, which minimize the effect of the load variations on the grid and facilitate resynchronization using existing resynchronization methods. The validation of the control technique is done using EMT and real-time simulations using metrics that are of concern to grid operators. This work could be further extended to consider the effect of variable grid strength and workload variations in controller design for GFMs. Furthermore, the analytical framework can be enriched by considering generation constraints such as energy constraints of resources. The load estimation approaches can be generalized to remove the dependency they have on specific types of workloads.

\section{Appendix}
\renewcommand{\thesubsection}{\Alph{subsection}}%
\subsection{PCC Voltage Under Load Variation}\label{subsec: voltage_mag}
\setcounter{equation}{0}
\renewcommand{\theequation}{A.\arabic{equation}}
From~\eqref{eq:KVL_islanded}, the source voltage magnitude $E_\mathrm{I}$ satisfies
\begin{equation}
    E^2_\mathrm{I}=V^2_\mathrm{m}+2R_\mathrm{f}P_\mathrm{l}+\frac{R^2_\mathrm{f}P^2_\mathrm{l}}{V^2_\mathrm{m}}+\frac{X^2_\mathrm{f}P^2_\mathrm{l}}{V^2_\mathrm{m}}
\end{equation}
which is a quadratic equation in $V^2_\mathrm{m}$, with roots
\begin{equation}\label{eq:quad_sol}
V^2_\mathrm{m}=\frac{(E^2_\mathrm{I}-2R_\mathrm{f}P_\mathrm{l})\pm\sqrt{(E^2_\mathrm{I}-2R_\mathrm{f}P_\mathrm{l})^2-4\vert Z_\mathrm{f}\vert^2P^2_\mathrm{l}}}{2}.
\end{equation}
Now, considering only the $+$ root, we obtain~\eqref{eq:load_voltage}.

\subsection{State-Space Model of the MDC}\label{app:ss}
\setcounter{equation}{0}
\renewcommand{\theequation}{B.\arabic{equation}}

With $p_\mathrm{m}=p_\mathrm{l}-p_\mathrm{g}$ and $p_\mathrm{g}=K_\mathrm{s}\delta_{\mathrm{gm}}$,~\eqref{eq:swing}--\eqref{eq:angle_diff} and~\eqref{eq:droop_dev} give, in the states $\omega_\mathrm{g}$, $\delta_{\mathrm{gm}}$ and the filter state $\rho_\mathrm{m}$,
\begin{equation}\label{eq:grid_interaction}
\begin{bmatrix}\dot\omega_\mathrm{g}\\ \dot\delta_{\mathrm{gm}}\\ \dot\rho_\mathrm{m}\end{bmatrix}=A\begin{bmatrix}\omega_\mathrm{g}\\ \delta_{\mathrm{gm}}\\ \rho_\mathrm{m}\end{bmatrix}+B_\mathrm{d}\,p_\mathrm{l}-b\,p^\mathrm{ref}_\mathrm{m},
\end{equation}
with $A$ and $b$ of~\eqref{eq:A_sys} and $B_\mathrm{d}=[0~0~\tfrac{1}{\tau_\mathrm{m}}]^\top$. The effect of the change of variable $\rho_\mathrm{m}'=\rho_\mathrm{m}-p^\mathrm{f}_\mathrm{l}$ will be described next.
\emph{Filter dynamics.} By the definition of $p^\mathrm{f}_\mathrm{l}$, $\tau_\mathrm{m}\dot p^\mathrm{f}_\mathrm{l}=p_\mathrm{l}-p^\mathrm{f}_\mathrm{l}$. Subtracting this from $\tau_\mathrm{m}$ times the third row of~\eqref{eq:grid_interaction},
\begin{equation}\label{eq:app_x3}
\tau_\mathrm{m}\dot\rho_\mathrm{m}'=\bigl(-\rho_\mathrm{m}-K_\mathrm{s}\delta_{\mathrm{gm}}+p_\mathrm{l}\bigr)-\bigl(p_\mathrm{l}-p^\mathrm{f}_\mathrm{l}\bigr)=-\rho_\mathrm{m}'-K_\mathrm{s}\delta_{\mathrm{gm}},
\end{equation}
which no longer contains $p_\mathrm{l}$.

\emph{Angle dynamics.} Substituting $\rho_\mathrm{m}=\rho_\mathrm{m}'+p^\mathrm{f}_\mathrm{l}$ in the second row of~\eqref{eq:grid_interaction} gives $\dot\delta_{\mathrm{gm}}=\omega_\mathrm{g}+n_\mathrm{m}\rho_\mathrm{m}'+n_\mathrm{m}\bigl(p^\mathrm{f}_\mathrm{l}-p^\mathrm{ref}_\mathrm{m}\bigr)$.

\emph{Frequency dynamics.} The first row contains neither $\rho_\mathrm{m}$ nor an input and is unchanged.

The three rows keep $A$, and the input moves from $B_\mathrm{d}p_\mathrm{l}$ in the filter row to $b\,p^\mathrm{f}_\mathrm{l}$ in the angle row, giving~\eqref{eq:imprint_mdc}.

\subsection{Disturbance Rejection}\label{app;disturb_reject}
\setcounter{equation}{0}
\renewcommand{\theequation}{C.\arabic{equation}}

\emph{Step 1 (closed loop).} Under~\eqref{eq:control_GFM}, $p^\mathrm{f}_\mathrm{l}-p^\mathrm{ref}_\mathrm{m}=(p_\mathrm{l}-\hat p_\mathrm{l})-(p_\mathrm{l}-p^\mathrm{f}_\mathrm{l})=e_\mathrm{p}-r$, and~\eqref{eq:imprint_mdc} becomes~\eqref{eq:closed_exact}, in which $p_\mathrm{l}$ appears only via $e_\mathrm{p}-r$, proving the first part of~(\romannum{1}).

\emph{Step 2 (residual).} By the definition of $p^\mathrm{f}_\mathrm{l}$ in~\eqref{eq:imprint_mdc}, $\tau_\mathrm{m}\dot p^\mathrm{f}_\mathrm{l}=p_\mathrm{l}-p^\mathrm{f}_\mathrm{l}=r$. Differentiating $r=p_\mathrm{l}-p^\mathrm{f}_\mathrm{l}$ gives $\tau_\mathrm{m}\dot r+r=\tau_\mathrm{m}\dot p_\mathrm{l}$, with $r(t_0)=0$ because $p^\mathrm{f}_\mathrm{l}(t_0)=p_\mathrm{l}(t_0)$. Hence $r(t)=\int_{t_0}^{t}e^{-(t-\sigma)/\tau_\mathrm{m}}\dot p_\mathrm{l}(\sigma)\,\mathrm{d}\sigma$, and, since $\int_0^\infty e^{-\sigma/\tau_\mathrm{m}}\mathrm{d}\sigma=\tau_\mathrm{m}$, $|r(t)|\le\tau_\mathrm{m}\sup_t|\dot p_\mathrm{l}|$, which completes~(\romannum{1}).

\emph{Step 3 (state trajectory).} For a function $q$ on $[t_0,t]$, let $\mathcal{I}(q):=\int_{t_0}^{t}e^{A(t-\sigma)}\,b\,q(\sigma)\,\mathrm{d}\sigma$. Let $\mathbf{x}^\mathrm{o}$ be the uncontrolled trajectory obtained from~\eqref{eq:imprint_mdc} by setting $p^\mathrm{ref}_\mathrm{m}=0$, given by
\begin{equation}\label{eq:app_xo}
\mathbf{x}^\mathrm{o}(t)=e^{A(t-t_0)}\mathbf{x}^\mathrm{o}(t_0)+\mathcal{I}(p^\mathrm{f}_\mathrm{l}).
\end{equation}
With $\hat p_\mathrm{l}=p_\mathrm{l}$ and $r=\tau_\mathrm{m}\dot p^\mathrm{f}_\mathrm{l}$ (Step~2),~\eqref{eq:closed_exact} gives
\begin{equation}\label{eq:app_xc}
\mathbf{x}(t)=e^{A(t-t_0)}\mathbf{x}(t_0)-\tau_\mathrm{m}\,\mathcal{I}(\dot p^\mathrm{f}_\mathrm{l}).
\end{equation}
Integrating by parts, with $\frac{\mathrm{d}}{\mathrm{d}\sigma}e^{A(t-\sigma)}=-Ae^{A(t-\sigma)}$, $e^{A\cdot0}=I$ at $\sigma=t$, and $A$ constant,
\begin{equation}\label{eq:app_ibp}
\mathcal{I}(\dot p^\mathrm{f}_\mathrm{l})=b\,p^\mathrm{f}_\mathrm{l}(t)-e^{A(t-t_0)}b\,p^\mathrm{f}_\mathrm{l}(t_0)+A\,\mathcal{I}(p^\mathrm{f}_\mathrm{l}),
\end{equation}
and, by~\eqref{eq:app_xo}, $\mathcal{I}(p^\mathrm{f}_\mathrm{l})=\mathbf{x}^\mathrm{o}(t)-e^{A(t-t_0)}\mathbf{x}^\mathrm{o}(t_0)$. Substituting~\eqref{eq:app_ibp} into~\eqref{eq:app_xc} and collecting terms,
\begin{equation*}
\begin{split}
\mathbf{x}(t)&=-\tau_\mathrm{m}\bigl(A\mathbf{x}^\mathrm{o}(t)+b\,p^\mathrm{f}_\mathrm{l}(t)\bigr)\\
&\quad+e^{A(t-t_0)}\Bigl(\mathbf{x}(t_0)+\tau_\mathrm{m}\bigl(A\mathbf{x}^\mathrm{o}(t_0)+b\,p^\mathrm{f}_\mathrm{l}(t_0)\bigr)\Bigr).
\end{split}
\end{equation*}
By~\eqref{eq:imprint_mdc} with $p^\mathrm{ref}_\mathrm{m}=0$, $\dot{\mathbf{x}}^\mathrm{o}(t)=A\mathbf{x}^\mathrm{o}(t)+b\,p^\mathrm{f}_\mathrm{l}(t)$ for all $t\geq t_0$, so the inner brackets are $\dot{\mathbf{x}}^\mathrm{o}(t)$ and $\dot{\mathbf{x}}^\mathrm{o}(t_0)$, giving~\eqref{eq:derivative_identity}.

\emph{Step 4 (stability).} The characteristic polynomial of $A$, multiplied by $M_\mathrm{g}\tau_\mathrm{m}$, is $a_3s^3+a_2s^2+a_1s+a_0$ with $a_3=M_\mathrm{g}\tau_\mathrm{m}$, $a_2=M_\mathrm{g}+D_\mathrm{g}\tau_\mathrm{m}$, $a_1=D_\mathrm{g}+K_\mathrm{s}M_\mathrm{g}n_\mathrm{m}+K_\mathrm{s}\tau_\mathrm{m}$ and $a_0=K_\mathrm{s}(1+n_\mathrm{m}D_\mathrm{g})$. All coefficients are positive by assumption and $a_2a_1-a_3a_0=M_\mathrm{g}D_\mathrm{g}+M_\mathrm{g}^2K_\mathrm{s}n_\mathrm{m}+D_\mathrm{g}^2\tau_\mathrm{m}+D_\mathrm{g}K_\mathrm{s}\tau_\mathrm{m}^2>0$, so $A$ is Hurwitz by the Routh--Hurwitz criterion. This proves~(\romannum{2}).

\emph{Step 5 (bound on $p_\mathrm{g}$).} By~\eqref{eq:closed_exact}, $\mathbf{x}(t)=e^{A(t-t_0)}\mathbf{x}(t_0)+\mathcal{I}(e_\mathrm{p}-r)$. Premultiplying by $K_\mathrm{s}\mathbf{e}_2^\top$, so that the left side is $K_\mathrm{s}\delta_{\mathrm{gm}}=p_\mathrm{g}$, and bounding the integrand of $\mathcal{I}$ by $|K_\mathrm{s}\mathbf{e}_2^\top e^{A(t-\sigma)}b|\sup_{[t_0,t]}|e_\mathrm{p}-r|$ gives~\eqref{eq:pg_bound}, since $\int_{t_0}^{t}|K_\mathrm{s}\mathbf{e}_2^\top e^{A(t-\sigma)}b|\,\mathrm{d}\sigma\le\int_0^\infty\bigl|K_\mathrm{s}\,\mathbf{e}_2^\top e^{As}b\bigr|\,\mathrm{d}s$; the right-hand side of the inequality, $\gamma_{p_\mathrm{g}}$, is finite because $A$ is Hurwitz (Step~4). This proves~(\romannum{3}).

\subsection{Analytical Estimator Design}\label{app:analytical_est}
\setcounter{equation}{0}
\renewcommand{\theequation}{D.\arabic{equation}}
Consider the polynomial in~\eqref{eq:est_analytical}, and let $y$ be an $n\times 1$ vector, such that $ y(\tau)=\begin{bmatrix}
        1&\tau&\tau^2&\cdots& \tau^{n-1}
    \end{bmatrix}^\top,$
and $a(T)$ such that $a^\top(T)=\begin{bmatrix}
        a_1(T)&a_2(T)&\cdots& a_n(T)
    \end{bmatrix}$.
Now, we rewrite~\eqref{eq:est_analytical} as
\begin{equation}\label{eq:p_new}
   \hat{P}_\mathrm{l}(T, t)=  a^\top(T)y(\tau),~\tau=T-t.
\end{equation}
 Using this, the objective function~\eqref{eq:analytical_cost} can be rewritten as $\mathcal{L}_\mathrm{A}(T)=\int^{T^-}_{T-T_\mathrm{w}}\left(P_\mathrm{l}(t)-a^\top(T)y(T-t)\right)^2 \mathrm{d}t=\|P_\mathrm{l}-\hat{P}_\mathrm{l}(T,\cdot)\|^2$, where $\langle f,g\rangle=\int^{T^-}_{T-T_\mathrm{w}}f(t)g(t)\,\mathrm{d}t$ is the inner product of the Hilbert space $L^2[T-T_\mathrm{w},T^-]$ ($L^2[T-T_\mathrm{w},T^-]$ is the space of square-integrable signals on the interval $[T-T_\mathrm{w},T^-]$), and $\|f\|=\sqrt{\langle f,f\rangle}$.
In order to obtain $a(T)$ such that $\mathcal{L}_\mathrm{A}(T)$ is minimized, considering the $n$-dimensional space $M$ such that $M=\mathrm{span}\{1,T-t,(T-t)^2,\cdots,(T-t)^{n-1}\}$ of functions on $[T-T_\mathrm{w},T^-]$, we have, using the classical projection theorem~\cite{Luenberger}, $P_\mathrm{l}(t)-\hat{P}_\mathrm{l}(T, t)\perp M$ ($\perp$ denotes orthogonal subspaces), i.e., $\langle P_\mathrm{l}(t)-\hat{P}_\mathrm{l}(T, t),(T-t)^k\rangle=0,~\text{for all}~k=0,1,\ldots,n-1$. Because of the orthogonality, we can write, for all $k$:
\begin{equation}\label{eq:inner_pdt_orth}
   \int^{T^-}_{T-T_\mathrm{w}}\left(P_\mathrm{l}(t)-\hat{P}_\mathrm{l}(T,t)\right)(T-t)^k\mathrm{d}t=0.
\end{equation}
Differentiating~\eqref{eq:inner_pdt_orth} with respect to $T$ by the Leibniz integral rule, with integrand $f(T,t)=\left(P_\mathrm{l}(t)-\hat{P}_\mathrm{l}(T,t)\right)(T-t)^k$ and limits $T-T_\mathrm{w}$ and $T^-=T-h$, both of unit derivative since $h$ is fixed, the boundary terms are $f(T,T^-)=e_\mathrm{A}(T)h^k$ and $f(T,T-T_\mathrm{w})=e_\mathrm{w}(T)T_\mathrm{w}^k$. Inside the integral, $\frac{\partial f}{\partial T}=-\frac{\partial\hat{P}_\mathrm{l}(T,t)}{\partial T}(T-t)^k+k\left(P_\mathrm{l}(t)-\hat{P}_\mathrm{l}(T,t)\right)(T-t)^{k-1}$, where, from~\eqref{eq:p_new}, $\frac{\partial\hat{P}_\mathrm{l}(T,t)}{\partial T}=\sum_{i=1}^n c_i(T)(T-t)^{i-1}$, with $c_i=\frac{\mathrm{d}a_i}{\mathrm{d}T}+i\,a_{i+1}$ and $a_{n+1}=0$; the integral of the second term vanishes by~\eqref{eq:inner_pdt_orth} with $k-1$ in place of $k$ (it is zero for $k=0$). Since~\eqref{eq:inner_pdt_orth} holds for every $T$, its derivative with respect to $T$ is zero; evaluating the integral gives
\begin{equation}\label{eq:window_deriv}
   e_\mathrm{A}(T)h^k-e_\mathrm{w}(T)T_\mathrm{w}^k=\textstyle\sum^n_{i=1}c_i(T)\,\frac{T_\mathrm{w}^{i+k}-h^{i+k}}{i+k}.
\end{equation}
Since $h\ll T_\mathrm{w}$, the terms in $h$ are neglected, i.e., $h^k$ is replaced by $\delta_{k0}$ ($\delta_{k0}=1$ for $k=0$ and $0$ otherwise) and $h^{i+k}$ by $0$. Dividing by $T_\mathrm{w}^k$, \eqref{eq:window_deriv} then simplifies to
\begin{equation}\label{eq:analytical_scalar_coeff}
   e_\mathrm{A}(T)\delta_{k0}-e_\mathrm{w}(T)= \textstyle\sum^n_{i=1}c_i(T)\,\frac{T_\mathrm{w}^i}{k+i},
\end{equation}
for all $k=0,\dots,n-1$, and, using~\eqref{eq:analytical_scalar_coeff} and taking the pertinent matrix inverse, we obtain~\eqref{eq:analytic_coeff}.

\bibliographystyle{IEEEtran}
\bibliography{DC_control,standards}

\end{document}